\documentclass[aps,prd,preprint,nofootinbib,
superscriptaddress]{revtex4-1}
\usepackage[T1]{fontenc}
\usepackage{graphicx}
\usepackage{amsmath,amssymb,mathrsfs,bm,graphicx}
\usepackage{hyperref}

\newcommand{\plotfile}[2]{\IfFileExists{#1}{\includegraphics[width=#2\linewidth]{#1}}{\fbox{\parbox{0.8\linewidth}{\centering Figure pending: \texttt{\detokenize{#1}}}}}}
\graphicspath{
{/Users/jorgegamboa/Desktop/Gravity_LIGO/}
{/Users/jorgegamboa/Downloads/}
}
\begin{document}
\title{Berry Geometry, Chromomagnetic Sectors, and Collective Radiation in Quantum Gravity}
\author{J. Gamboa}
\affiliation{Departamento de F\'isica, Universidad de Santiago de Chile, Casilla 307, Santiago, Chile}
\begin{abstract}
We investigate the quantum dynamics of the gravitational
field in the deep infrared, starting from an asymptotic
formulation in which the Regge--Teitelboim charge
generates quantum evolution relative to an asymptotic
observer. A Born--Oppenheimer separation within the
gravitational degrees of freedom induces a matrix-valued
Berry connection that modifies the quantum realization
of the asymptotic charge and gives rise to a magnetic
algebra in the reduced gravitational configuration
space, independently of the post-Newtonian expansion.
Within a regulated quadratic approximation, we explicitly
calculate a nonvanishing chromomagnetic curvature
associated with an excited gravitational multiplet,
despite the vanishing local curvature of the
nondegenerate real vacuum. We investigate the geometric
and topological properties of the resulting magnetic
algebra and derive the collective excitation spectrum
in its diagonal realization. For a finite nonzero
infrared magnetic frequency, the spectrum exhibits
a gapped branch and a gapless branch with quadratic
dispersion. The renormalization group governs the
scale dependence of these collective excitations.
Within an effective radiative model with symmetric
branch weights, the induced quantum geometry modifies
the quadrupole luminosity of a binary system,
generating a relative $-3$PN correction to the
inspiral phase. A Bayesian analysis of GW170817,
using two waveform approximants and two prior measures,
constrains the energy splitting between the collective
gravitational branches to
$\hbar(\omega_+-\omega_-)\lesssim
10^{-14}\,\mathrm{eV}$ at $90\%$ posterior credibility
within the adopted radiative model. This observational
bound constrains the ratio between the induced Berry
curvature and the effective gravitational inertia,
providing quantitative boundary data for the
renormalization-group description of the deep-infrared
gravitational sector.
\end{abstract}
\maketitle

\section{Introduction}

The formulation of a quantum theory of the gravitational
field raises conceptual difficulties concerning the status
of the observer, the definition of physical time, and the
identification of gravitational observables. Unlike
conventional quantum mechanics, where the observer can
be operationally distinguished from the system being
quantized, in gravity the observer, the measuring
apparatus, and the physical clocks are embedded in the
dynamical spacetime geometry.

An asymptotic formulation provides a natural setting in
which this operational distinction can be recovered.
For asymptotically flat geometries, the asymptotic
structure supplies a notion of physical time and a
corresponding generator of evolution. The Hamiltonian
formulation of general relativity developed by Arnowitt,
Deser, and Misner, together with the analysis of surface
terms by Regge and Teitelboim, provides the classical
framework for this construction \cite{ADM,RT}.

Our starting point is that the asymptotic charge,
when realized on the reduced physical phase space,
generates quantum evolution relative to an asymptotic
observer. The gravitational constraints determine the
physical degrees of freedom, whereas the asymptotic
charge governs their evolution. This distinction allows
us to formulate gravitational quantum dynamics without
introducing a privileged external time in the bulk.

A second fundamental aspect concerns the infrared
structure of the gravitational field. The long-range
character of interactions mediated by massless fields
requires distinguishing physical dressed states from
the bare states of perturbation theory. The pioneering
work of Weinberg and the construction of dressed
asymptotic states by Kulish and Faddeev illustrate the
importance of this distinction \cite{Chung,Kibble,KulishFaddeev,Weinberg}.

The question addressed in this work is whether the
infrared reorganization of the gravitational degrees
of freedom can be incorporated directly into the
Hamiltonian formulation, thereby modifying the geometry
of the physical configuration space and the collective
excitation spectrum of the quantum gravitational field.

To investigate this possibility, we introduce a
Born--Oppenheimer separation between slow and fast
degrees of freedom belonging to the gravitational
field itself. The dependence of the fast quantum
states on the slow gravitational configurations
induces a Berry connection \cite{Berry,Simon},
which becomes matrix-valued when the retained
adiabatic subspace is multidimensional
\cite{WilczekZee}.

The projected gravitational momenta consequently satisfy
the algebra
\begin{equation}
[\Pi_A,\Pi_B]
=
i\hbar^2\mathcal{F}_{AB},
\label{eq:intro_magnetic_algebra}
\end{equation}
where $\mathcal{F}_{AB}$ denotes the curvature of the
induced connection and the indices $A,B$ label physical
coordinates in the reduced gravitational configuration
space.

The magnetic algebra is therefore a consequence of the
adiabatic projection rather than an independent
modification of the canonical structure of gravity.
The gravitational supermetric determines the kinetic
geometry, while the Berry curvature introduces an
additional geometric structure into the reduced
Hamiltonian. Their interplay gives rise to a generalized
Landau problem in the space of gravitational
configurations.

The post-Newtonian expansion plays a complementary
and independent role. The static Newtonian approximation
does not contain propagating gravitational degrees of
freedom and is therefore insufficient for investigating
the quantum dynamics of gravitational radiation.
The inclusion of relativistic corrections, together
with the dynamical radiative sector, provides the
physical framework in which the adiabatic separation
can be implemented. Thus, the post-Newtonian expansion
organizes the gravitational dynamics, whereas the
Born--Oppenheimer projection determines its induced
quantum geometry.

Within a regulated quadratic approximation, we
explicitly calculate the Berry curvature associated
with an excited gravitational multiplet. While the
real nondegenerate vacuum has vanishing local curvature,
the excited multiplet exhibits a nonvanishing
matrix-valued curvature. This calculation illustrates
how a chromomagnetic structure can emerge from the
quantum gravitational degrees of freedom.

The resulting magnetic algebra has the same
mathematical structure as that encountered in
continuous topological insulators
\cite{GamboaMendez}.\footnote{For early developments
of the spin-Hall insulator and the quantum spin
Hall effect, see
Refs.~\cite{MurakamiNagaosaZhang,BernevigZhang}.}
This algebraic correspondence provides a useful
framework for investigating the geometric,
spectral, and possible topological properties
of the gravitational sector, independently of
the condensed-matter realization of the algebra.

For a diagonal realization of the induced curvature,
the collective gravitational Hamiltonian admits two
excitation branches. When the effective magnetic
frequency approaches a finite nonzero infrared value,
one branch develops an energy gap, whereas the other
remains gapless with a quadratic dispersion relation.
The characteristic energy scale is
\begin{equation}
E_B=\frac{\hbar^2|B|}{I},
\label{eq:intro_Berry_scale}
\end{equation}
where $B$ characterizes the induced curvature and $I$
denotes the effective gravitational inertia.

This scale characterizes the collective dynamics of
the dressed gravitational field rather than a
fundamental graviton mass. Its infrared behavior is
determined by the relative scale dependence of the
curvature and the kinetic kernel, motivating a
renormalization-group description of the collective
sector.

Gravitational radiation provides a natural setting
for investigating the observable consequences of this
quantum geometry. Under explicit assumptions concerning
the coupling of gravitational sources to the collective
branches, we derive a modification of the quadrupole
luminosity of a binary system. The corresponding
inspiral phase acquires a relative $-3$PN correction,
with a characteristic frequency dependence
proportional to $f^{-11/3}$.

A Bayesian analysis of GW170817
\cite{GW} constrains
the associated collective energy scale to be of order
$10^{-14}\,\mathrm{eV}$ or smaller at the $90\%$
credibility level within the effective radiative model
considered here. Gravitational-wave observations thus
provide a means of constraining the energy scale
associated with the emergent quantum geometry.

The physical motivation of this construction is analogous
to that underlying the Born--Oppenheimer approximation
in molecular physics, where the induced Berry connection
modifies the low-energy spectrum without replacing the
underlying quantum theory (see Ref.~\cite{ShapereWilczek}
and references therein). Similarly, the adiabatic
reorganization of the gravitational degrees of freedom
may generate geometric corrections to the collective
infrared dynamics while retaining general relativity
as the underlying classical theory.

The present work extends the asymptotic formulation
of quantum gravity developed in Ref.~\cite{GamboaTapia},
where the geometric organization of the infrared
Hilbert space, including holonomies and possible
superselection sectors, was investigated. Here we
concentrate on the dynamical consequences of the
induced geometry, connecting the magnetic algebra
of the gravitational momenta with the collective
excitation spectrum, its renormalization-group
behavior, and its response to gravitational sources.

The paper is organized as follows. Section II
establishes the asymptotic quantum formulation and
derives the geometric contribution induced by the
Born--Oppenheimer projection. Section III provides
an explicit calculation of the gravitational Berry
curvature. Section IV investigates the associated
chromomagnetic geometry and its topological
properties. Section V determines the collective
excitation spectrum, while Sec.~VI formulates its
renormalization-group evolution. Sections VII and
VIII develop the radiative consequences of this
construction. Section IX presents the Bayesian
analysis of GW170817, and Sec.~X contains the
discussion and conclusions.
%%%%%%%%%%%%%%%%%%%%%%%%%%%%%%%%%%%%%%%%%%%%%%%%%%%%%%%%%%%%%%%%%%%%%%%%%%%%%%%%%%
%%%%%%%%%%%%%%%%%%%%%%%%%%%%%%%%%%%%%%%%%%%%%%%%%%%%%%%%%%%%%%%%%%%%%%%%%%%%%%%%%%
%%%%%%%%%%%%%%%%%%%%%%%%%%%%%%%%%%%%%%%%%%%%%%%%%%%%%%%%%%%%%%%%%%%%%%%%%%%%%%%%%%

\section{Physical foundations and construction of the
gravitational Hamiltonian}

We establish the physical framework in which the
asymptotic charge generates quantum evolution relative
to an asymptotic observer. After identifying the
independent gravitational degrees of freedom, we
construct the reduced Hamiltonian and implement a
Born--Oppenheimer separation within the gravitational
field itself. The resulting Berry connection
incorporates the geometry of the dressed gravitational
states into the asymptotic Hamiltonian.

\subsection{The asymptotic observer and quantum evolution}

In conventional quantum mechanics, the observer can
be operationally distinguished from the system being
quantized. In gravity, however, the observer, the
measuring apparatus, and the physical clocks are
embedded in the dynamical spacetime geometry
\cite{Isham,Kuchar,Anderson}.
An observer located in the bulk should therefore,
in principle, be included in the quantum description.

We consider instead geometries admitting an asymptotic
structure,
\begin{equation}
g_{\mu\nu}(x)\longrightarrow\eta_{\mu\nu},
\qquad r\longrightarrow\infty,
\end{equation}
with respect to which the observer can be operationally
separated from the gravitational system. The
backreaction of the observer is assumed negligible,
and physical time is defined relative to the
asymptotic geometry.

Spatial asymptoticity should be distinguished from
the temporal asymptoticity of the scattering matrix.
In conventional scattering theory,
\begin{equation}
|\Psi_{\mathrm{out}}\rangle
=
S|\Psi_{\mathrm{in}}\rangle,
\end{equation}
where the asymptotic states are defined in the limits
$t\rightarrow\pm\infty$. Here, the asymptotic condition
also specifies the spatial region in which the observer
and the measurement operations are defined.
Quantum evolution can consequently be considered over
finite intervals of asymptotic physical time.

In Hamiltonian general relativity, the differentiable
generator is
\begin{equation}
H[N,N^i]
=
\int_\Sigma d^3x
\left(
N\mathcal H_\perp+N^i\mathcal H_i
\right)
+Q_{\mathrm{RT}}[N,N^i],
\end{equation}
where $\mathcal H_\perp$ and $\mathcal H_i$ denote the
Hamiltonian and momentum constraints, respectively,
and $Q_{\mathrm{RT}}$ is the asymptotic charge.

Constraints smeared with parameters vanishing
asymptotically generate proper gauge transformations,
whereas nontrivial asymptotic parameters may generate
physical symmetries. Formally, physical quantum states
satisfy
\begin{equation}
\widehat{\mathcal H}_\perp(x)\Psi=0,
\qquad
\widehat{\mathcal H}_i(x)\Psi=0.
\end{equation}

For asymptotic time translations,
\begin{equation}
N\longrightarrow 1,
\qquad
N^i\longrightarrow 0,
\end{equation}
the physical generator is the charge
\begin{equation}
Q_{\mathrm{RT}}
=
\frac{c^4}{16\pi G_N}
\lim_{R\rightarrow\infty}
\int_{S_R}dS_i
\left(
\partial_jg_{ij}-\partial_ig_{jj}
\right),
\label{eq:RT_surface_charge}
\end{equation}
which coincides with the ADM energy,
\begin{equation}
Q_{\mathrm{RT}}=M_{\mathrm{ADM}}c^2.
\end{equation}

At this stage, the identification of the asymptotic
charge as the generator of time translations allows
us to formulate a preliminary quantum description
of the gravitational field relative to the
asymptotic observer.
Before incorporating the infrared reorganization
of the gravitational degrees of freedom, this
description takes the form
\begin{equation}
i\hbar\frac{\partial\Psi[g,t_\infty]}
{\partial t_\infty}
=
\widehat Q_{\mathrm{RT}}\Psi[g,t_\infty].
\label{eq:asymptotic_schrodinger}
\end{equation}

The gravitational constraints determine the physical
state space, while the asymptotic charge generates
evolution within that space. However, Eq.~(10)
does not yet constitute the complete quantum
description in the deep infrared. Neither the
realization of the asymptotic charge as a quantum
operator nor the physical interpretation of the
wave functional can be established independently
of the infrared structure of the gravitational
states.

In the deep infrared, the Born--Oppenheimer
separation reorganizes the gravitational degrees
of freedom and induces a Berry connection in the
physical configuration space. As will be shown below, the adiabatic projection
modifies the quantum realization of the asymptotic
charge through the induced Berry connection.
The corresponding wave functional describes the
dressed gravitational degrees of freedom.

Although this geometric contribution modifies
the generator of asymptotic evolution, the
quantum mechanical structure of the theory is
preserved. In particular, provided that the corresponding quantum generator admits
a self-adjoint realization on the reduced
physical Hilbert space, the evolution operator
\begin{equation}
U(t_\infty)
=
\exp\left(
-\frac{i}{\hbar}t_\infty\widehat Q_{\mathrm{RT}}
\right)
\end{equation}
is unitary and preserves the physical inner product.

For an asymptotic observable,
\begin{equation}
\langle\mathcal O_\infty\rangle_{t_\infty}
=
\langle\Psi(t_\infty)|
\widehat{\mathcal O}_\infty
|\Psi(t_\infty)\rangle,
\end{equation}
the corresponding Heisenberg equation is
\begin{equation}
\frac{d\widehat{\mathcal O}_\infty}{dt_\infty}
=
\frac{i}{\hbar}
[\widehat Q_{\mathrm{RT}},
\widehat{\mathcal O}_\infty]
+
\frac{\partial\widehat{\mathcal O}_\infty}
{\partial t_\infty}.
\end{equation}

This formulation retains the conventional structure
of quantum mechanics without introducing a privileged
external time in the bulk. Spatial infinity, where
the ADM energy is defined, and null infinity, where
radiative observables are naturally formulated, are
related through the corresponding gravitational
boundary conditions.

The asymptotic formulation therefore establishes
the quantum mechanical framework, whereas its
physical realization in the deep infrared requires
the adiabatic projection developed in the following
sections.

\subsection{Newtonian limit and post-Newtonian dynamics}

The simplest realization of
Eq.~(\ref{eq:asymptotic_schrodinger}) is obtained
from a static weak-field configuration,
\begin{equation}
g_{ij}
=
\left(1-\frac{2\phi}{c^2}\right)\delta_{ij},
\end{equation}
where $\phi$ is the Newtonian potential.

At this order,
\begin{equation}
\partial_jg_{ij}-\partial_ig_{jj}
=
\frac{4}{c^2}\partial_i\phi,
\end{equation}
and the charge becomes
\begin{equation}
Q_{\mathrm{RT}}
=
\frac{c^2}{4\pi G_N}
\int_{S_\infty}
\nabla\phi\cdot d\mathbf S.
\end{equation}

For a localized source of mass $M$,
\begin{equation}
\phi(r)=-\frac{G_NM}{r},
\end{equation}
we obtain
\begin{equation}
Q_{\mathrm{RT}}=Mc^2.
\end{equation}

In a sector of fixed mass, the solution of the
asymptotic quantum evolution equation is therefore
\begin{equation}
\Psi[g,t_\infty]
=
\exp\left(-\frac{iMc^2t_\infty}{\hbar}\right)
\Psi[g,0].
\end{equation}

Although this evolution is unitary, it contains only
a global phase and does not reveal the internal
dynamics of the gravitational field.

To incorporate dynamical contributions, consider the
post-Newtonian expansion of the spatial metric,
\begin{equation}
g_{ij}
=
\delta_{ij}
-\frac{2\phi}{c^2}\delta_{ij}
+\frac{u_{ij}}{c^4}
+\frac{v_{ij}}{c^6}
+\cdots,
\end{equation}
where $u_{ij}$ and $v_{ij}$ are determined by
Einstein's equations and the gravitational constraints.

Substitution into Eq.~(\ref{eq:RT_surface_charge})
gives
\begin{equation}
\begin{split}
Q_{\mathrm{RT}}
={}&
\frac{c^2}{4\pi G_N}
\int_{S_\infty}dS_i\,\partial_i\phi
\\
&+
\frac{1}{16\pi G_N}
\int_{S_\infty}dS_i
(\partial_ju_{ij}-\partial_iu_{jj})
\\
&+
\frac{1}{16\pi G_Nc^2}
\int_{S_\infty}dS_i
(\partial_jv_{ij}-\partial_iv_{jj})
+\cdots.
\end{split}
\end{equation}

This expansion identifies the contributions of
successive metric orders to the asymptotic energy.
Its evaluation requires a global solution or an
appropriate matching between the near-zone and
exterior gravitational fields.

For a binary system, the conservative contribution
to the charge can be organized as
\begin{equation}
Q_{\mathrm{cons}}
=
M_0c^2+H_{\mathrm N}
+\frac{1}{c^2}H_{\mathrm{1PN}}
+\frac{1}{c^4}H_{\mathrm{2PN}}
+\cdots,
\end{equation}
where $M_0=m_1+m_2$ is the sum of the rest masses.

In the center-of-mass frame, the Newtonian Hamiltonian
is
\begin{equation}
H_{\mathrm N}
=
\frac{\mathbf p^2}{2\mu}
-\frac{G_NM_0\mu}{r},
\end{equation}
with $\mu=m_1m_2/M_0$.

Unlike the static fixed-mass configuration, this
Hamiltonian describes nontrivial orbital dynamics.
Nevertheless, the gravitational interaction remains
instantaneous, and the gravitational field has no
independent propagating degrees of freedom within
this approximation. Quantizing $H_{\mathrm N}$ would
therefore amount to quantizing the relative motion
of the two bodies rather than the radiative
gravitational field.

The quantum dynamics considered here requires
retaining the physical radiative degrees of freedom,
together with the post-Newtonian description of
the source. The conservative PN expansion and the
radiative gravitational sector are complementary
ingredients of this construction.

\subsection{Constraint reduction and the gravitational
Hamiltonian}

The surface representation
(\ref{eq:RT_surface_charge}) depends explicitly on
the spatial metric and its spatial derivatives,
but not on the canonical momenta. The momentum
dependence of the charge arises upon solving the
gravitational constraints and expressing the metric
in terms of the independent physical variables.

To make this structure explicit, consider an ADM-type
parametrization,
\begin{equation}
g_{ij}
=
\left(1+\frac{\varphi}{8}\right)^4\delta_{ij}
+h_{ij}^{\mathrm{TT}},
\end{equation}
where
\begin{equation}
\partial_ih_{ij}^{\mathrm{TT}}=0,
\qquad
h_{ii}^{\mathrm{TT}}=0.
\end{equation}

The transverse-traceless components describe the
radiative degrees of freedom, while the conformal
variable and the remaining nonradiative components
are determined by the constraints.

With the appropriate asymptotic falloff, the charge
takes the form
\begin{equation}
Q_{\mathrm{RT}}
=
-\frac{c^4}{16\pi G_N}
\int_{S_\infty}
\nabla\varphi\cdot d\mathbf S.
\end{equation}

In the absence of additional internal boundary terms,
Gauss's theorem yields
\begin{equation}
Q_{\mathrm{RT}}
=
-\frac{c^4}{16\pi G_N}
\int_\Sigma d^3x\,\nabla^2\varphi.
\label{eq:RT_volume}
\end{equation}

Introducing the expansion
\begin{equation}
\varphi
=
\frac{\varphi_2}{c^2}
+\frac{\varphi_4}{c^4}
+\frac{\varphi_6}{c^6}
+\cdots,
\end{equation}
with $\varphi_2=-4\phi$, we obtain
\begin{equation}
\begin{split}
Q_{\mathrm{RT}}
=
-\frac{1}{16\pi G_N}
\int_\Sigma d^3x
\bigg(
&c^2\nabla^2\varphi_2
+\nabla^2\varphi_4
\\
&+\frac{1}{c^2}\nabla^2\varphi_6
+\cdots
\bigg).
\end{split}
\end{equation}

The functions $\varphi_{2n}$ are determined
order by order by the gravitational constraints.
In units $c=1$, the vacuum Hamiltonian constraint
is \cite{DeWitt}
\begin{equation}
\mathcal H_\perp
=
16\pi G_N\mathcal G_{ijkl}[g]\pi^{ij}\pi^{kl}
-\frac{\sqrt g}{16\pi G_N}\,{}^{(3)}R
\approx0,
\end{equation}
where
\begin{equation}
\mathcal G_{ijkl}[g]
=
\frac{1}{2\sqrt g}
\left(
g_{ik}g_{jl}
+g_{il}g_{jk}
-g_{ij}g_{kl}
\right)
\end{equation}
is the DeWitt supermetric.

The constraints relate the nonradiative components
of the metric to the independent physical variables,
which we denote collectively by $(Q^A,P_A)$.
Consequently,
\begin{equation}
Q_{\mathrm{RT}}^{\mathrm{red}}[Q,P]
=
Q_{\mathrm{RT}}[g(Q,P)].
\label{eq:reduced_charge}
\end{equation}

In a sector admitting a quadratic expansion in the
physical momenta, the reduced charge has the form
\begin{equation}
Q_{\mathrm{RT}}^{\mathrm{red}}
=
E_{\mathrm{ref}}
+\frac{1}{2}P_A\mathcal G_{\mathrm{red}}^{AB}(Q)P_B
+V_{\mathrm{red}}(Q)
+\cdots,
\label{eq:reduced_gravitational_hamiltonian}
\end{equation}
where $\mathcal G_{\mathrm{red}}^{AB}$ is the
reduced inverse kinetic metric.

This metric is inherited from the gravitational
Hamiltonian through constraint reduction and need
not coincide with a simple restriction of the
original DeWitt supermetric.

In particular, the quadratic expansion around flat
space, after linearized constraint reduction and
canonical normalization of the two physical
polarizations, gives
\begin{equation}
H_2
=
\frac{1}{2}
\sum_{\lambda=1}^{2}
\int d^3x
\left[
p_\lambda^2
+c^2(\nabla q_\lambda)^2
\right].
\label{eq:quadratic_radiative_hamiltonian}
\end{equation}

The reduced charge thus contains independent
propagating gravitational degrees of freedom.
These provide the starting point for the
adiabatic construction developed below.

\subsection{Infrared dressing and Born--Oppenheimer
separation}

The existence of an asymptotic Hamiltonian does not
by itself determine the appropriate representation
of the gravitational states in the infrared.

The long-range character of gravity requires
distinguishing physical dressed states from the
bare states of perturbation theory. As in
electrodynamics, the existence of arbitrarily
low-energy massless excitations makes the conventional
asymptotic Fock representation insufficient in
general.

Rather than restricting the infrared construction
to scattering amplitudes, we investigate how the
reorganization of the gravitational degrees of
freedom enters the Hamiltonian itself.

We introduce a Born--Oppenheimer separation within
the reduced gravitational sector,
\begin{equation}
g_{ij}=G_{ij}+h_{ij},
\qquad
\pi^{ij}=P^{ij}+p^{ij},
\end{equation}
where $(G_{ij},P^{ij})$ and $(h_{ij},p^{ij})$
denote the slow and fast physical degrees of
freedom, respectively.

The gravitational wave functional is expanded as
\begin{equation}
\Psi[G,h,t_\infty]
=
\sum_a
\psi_a[G,t_\infty]\chi_a[h;G],
\label{eq:BO_gravitational_state}
\end{equation}
where the fast states satisfy
\begin{equation}
\widehat H_f[G]\chi_a[h;G]
=
E_a[G]\chi_a[h;G].
\label{eq:fast_spectral_problem}
\end{equation}

The dependence of the fast states on the slow
configurations implies that variations of $G_{ij}$
are accompanied by a reorganization of the fast
gravitational sector. In this sense, the states in
Eq.~(\ref{eq:BO_gravitational_state}) describe
adiabatically dressed gravitational configurations,
whose relation to the conventional infrared dressing
of asymptotic scattering states remains to be
established.

The validity of this description requires that
the retained spectral subspace be separated from
the remaining fast states by an energy gap
sufficiently large to suppress transitions induced
by the slow evolution. This spectral separation
provides the physical basis for the adiabatic
projection and determines the regime of validity
of the resulting effective Hamiltonian.

\subsection{Construction of the fast Hamiltonian}

Expanding the reduced charge around a slow
configuration gives
\begin{equation}
Q_{\mathrm{RT}}[G+h,P+p]
=Q_{\mathrm{RT}}[G,P]
+
Q_{\mathrm{RT}}^{(1)}[h,p;G,P]
+
Q_{\mathrm{RT}}^{(2)}[h,p;G,P]
+\cdots.
\end{equation}

For a background satisfying the equations of motion,
the linear terms can be eliminated by accounting
for the background evolution. The quadratic fast
Hamiltonian then has the general structure
\begin{eqnarray}
H_f[G,P]
&=&
\frac{1}{2}
\int d^3x\,d^3y
\big[
p^{ij}(x)K_{ij,kl}(x,y)p^{kl}(y)
+h_{ij}(x)V^{ij,kl}(x,y)h_{kl}(y) \nonumber 
\\
&+&2p^{ij}(x)C_{ij}{}^{kl}(x,y)h_{kl}(y)
\big],
\label{eq:general_fast_hamiltonian}
\end{eqnarray}
where the kernels $K$, $V$, and $C$ are determined
by the second variation of the reduced charge.
The mixed term is understood with the appropriate
Hermitian ordering upon quantization.

Since the DeWitt supermetric depends on the
spatial metric,
\begin{equation}
\mathcal G_{ijkl}[g]
=
\mathcal G_{ijkl}[G+h],
\end{equation}
eliminating the fast gravitational degrees of
freedom may also renormalize the kinetic geometry
of the slow sector. We parameterize this correction
as
\begin{equation}
\mathcal G_{\mathrm{eff}}^{AB}
=
\mathcal G_{\mathrm{red}}^{AB}
+\Delta\mathcal G_{\mathrm{BO}}^{AB}.
\label{eq:effective_kinetic_metric}
\end{equation}

To isolate the geometric mechanism responsible for
the induced Berry curvature, we retain the leading
kinetic structure and the principal symbol of the
fast fluctuations.

On a slowly varying background, using unit lapse
and vanishing shift locally where admissible,
the normalized polarization action is
\begin{equation}
\begin{split}
S_f
=
\frac{1}{2}
\sum_{\lambda=1}^{2}
\int dt_\infty\,d^3x\,\sqrt G
\big[
\dot h_\lambda^2
-c^2G^{ij}\partial_ih_\lambda
\partial_jh_\lambda
\big],
\end{split}
\end{equation}
where $G=\det G_{ij}$.

The canonical momenta are
\begin{equation}
p_\lambda=\sqrt G\,\dot h_\lambda,
\end{equation}
and the Legendre transformation gives
\begin{equation}
H_f[G]
=
\frac{1}{2}
\sum_{\lambda=1}^{2}
\int d^3x
\left[
\frac{p_\lambda^2}{\sqrt G}
+c^2\sqrt G\,G^{ij}
\partial_ih_\lambda\partial_jh_\lambda
\right].
\label{eq:fast_principal_hamiltonian}
\end{equation}

Consider a weak deformation of the slow metric,
\begin{equation}
G_{ij}=\delta_{ij}+\epsilon\gamma_{ij}.
\end{equation}

To first order in $\epsilon$,
\begin{equation}
G^{ij}
=
\delta^{ij}-\epsilon\gamma^{ij}
+O(\epsilon^2),
\end{equation}
and
\begin{equation}
\sqrt G
=
1+\frac{\epsilon}{2}\gamma^i{}_i
+O(\epsilon^2).
\end{equation}

Substituting these expressions into
Eq.~(\ref{eq:fast_principal_hamiltonian}), we obtain
\begin{equation}
H_f
=
H_f^{(0)}
+\epsilon\int d^3x\,\gamma_{ij}\mathcal O^{ij}
+O(\epsilon^2),
\label{eq:fast_hamiltonian_deformation}
\end{equation}
where
\begin{equation}
\mathcal O^{ij}
=
\frac{1}{4}
\sum_{\lambda=1}^{2}
\big[
-\delta^{ij}p_\lambda^2
+c^2\delta^{ij}(\nabla h_\lambda)^2-2c^2\partial^ih_\lambda\partial^jh_\lambda
\big].
\label{eq:gravitational_deformation_operator}
\end{equation}

The operator $\mathcal O^{ij}$ determines the
response of the fast gravitational fluctuations
to slow metric deformations. It provides the
explicit coupling required for the curvature
calculation in the following section.

This principal-symbol approximation omits
subleading tensor, extrinsic-curvature, and
polarization-transport contributions. The
deformation parameter $\epsilon$ characterizes
the amplitude of the slow metric deformation
and is not identified with a particular PN order.

\subsection{Induced Berry geometry and magnetic algebra}

The dependence of the retained fast states on the
slow gravitational configurations induces the
matrix-valued Berry connection
\begin{equation}
\mathcal A_{ab}^{ij}(x;G)
=
i\left\langle
\chi_a
\left|
\frac{\delta}{\delta G_{ij}(x)}
\right|
\chi_b
\right\rangle.
\label{eq:gravitational_berry_connection}
\end{equation}

In collective coordinates $Q^A$ on the reduced
configuration space, this connection becomes
\begin{equation}
(\mathcal A_A)_{ab}
=
i\langle\chi_a|\partial_A\chi_b\rangle.
\end{equation}

Orthonormality of the fast states implies
\begin{equation}
\mathcal A_A^\dagger=\mathcal A_A.
\end{equation}

The corresponding geometric transport is
\begin{equation}
U_B(C)
=
\mathcal P
\exp\left(
i\int_C\mathcal A_A\,dQ^A
\right),
\end{equation}
which is unitary.

Projecting the gravitational momenta onto the
retained adiabatic subspace gives
\begin{equation}
\Pi_A
=
-i\hbar\partial_A-\hbar\mathcal A_A.
\label{eq:projected_gravitational_momenta}
\end{equation}

The induced curvature is
\begin{equation}
\mathcal F_{AB}
=
\partial_A\mathcal A_B
-\partial_B\mathcal A_A
-i[\mathcal A_A,\mathcal A_B],
\label{eq:gravitational_berry_curvature}
\end{equation}
and the projected momenta satisfy
\begin{equation}
[\Pi_A,\Pi_B]
=
i\hbar^2\mathcal F_{AB}.
\label{eq:gravitational_magnetic_algebra}
\end{equation}

In functional notation, the corresponding algebra
takes the form
\begin{equation}
\begin{split}
[\Pi^{ij}(x),\Pi^{kl}(y)]
=
i\hbar^2
\mathcal F^{ij,kl}(x,y),
\end{split}
\end{equation}
where
\begin{equation}
\mathcal F^{ij,kl}(x,y)
=
\frac{\delta\mathcal A^{kl}(y)}
{\delta G_{ij}(x)}
-
\frac{\delta\mathcal A^{ij}(x)}
{\delta G_{kl}(y)}-i[\mathcal A^{ij}(x),\mathcal A^{kl}(y)].
\end{equation}

The functional derivatives in these expressions
are understood along the physical directions of
the reduced gravitational configuration space.

The emergence of this magnetic algebra is a
consequence of the Born--Oppenheimer projection
and is independent of the post-Newtonian
expansion. The latter organizes the gravitational
dynamics, whereas the adiabatic projection
determines the induced quantum geometry.

\subsection{Geometric contribution to the asymptotic charge}

The physical significance of the induced connection
can be understood directly from the reduced
gravitational Lagrangian,
\begin{equation}
L_{\mathrm{red}}
=
\frac{1}{2}M_{AB}(Q)\dot Q^A\dot Q^B
-V_{\mathrm{red}}(Q),
\end{equation}
where $M_{AB}$ is the kinetic metric and its
inverse is denoted by $M^{AB}$.

In an Abelian adiabatic sector, the Berry
contribution is
\begin{equation}
L_B=\hbar\mathcal A_A(Q)\dot Q^A.
\end{equation}

The effective Lagrangian becomes
\begin{equation}
L_{\mathrm{eff}}
=
\frac{1}{2}M_{AB}\dot Q^A\dot Q^B
+\hbar\mathcal A_A\dot Q^A
-V_{\mathrm{red}}.
\end{equation}

The canonical and kinetic momenta are therefore
\begin{equation}
P_A
=
M_{AB}\dot Q^B+\hbar\mathcal A_A,
\end{equation}
and
\begin{equation}
\Pi_A
=
P_A-\hbar\mathcal A_A
=
M_{AB}\dot Q^B,
\end{equation}
respectively.

The Legendre transformation yields
\begin{equation}
Q_{\mathrm{RT}}^{\mathrm{BOB}}
=
E_{\mathrm{ref}}
+\frac{1}{2}M^{AB}\Pi_A\Pi_B
+V_{\mathrm{red}}.
\label{eq:BOB_charge}
\end{equation}

Retaining the vector contribution induced by the
Berry connection, the asymptotic charge can be
written in terms of the canonical momenta as
\begin{equation}
Q_{\mathrm{RT}}^{\mathrm{BOB}}
=
Q_{\mathrm{RT}}^{\mathrm{red}}+S_B,
\label{eq:geometric_charge}
\end{equation}
where
\begin{equation}
S_B
=
-\hbar M^{AB}P_A\mathcal A_B
+\frac{\hbar^2}{2}
M^{AB}\mathcal A_A\mathcal A_B.
\label{eq:berry_charge_contribution}
\end{equation}

Equation~(\ref{eq:geometric_charge}) shows that the
Born--Oppenheimer projection induces a geometric
contribution to the asymptotic charge, understood
as the Hamiltonian governing quantum evolution.

The geometry of the dressed gravitational states
is thus incorporated into the asymptotic Hamiltonian
through the covariantization of the physical
gravitational momenta.

In the classical Abelian description, the kinetic
variables satisfy
\begin{equation}
\{Q^A,Q^B\}=0,
\qquad
\{Q^A,\Pi_B\}=\delta^A{}_B,
\end{equation}
and
\begin{equation}
\{\Pi_A,\Pi_B\}
=
\hbar\mathcal F_{AB}.
\end{equation}

The Berry curvature consequently modifies the
symplectic structure in the kinetic variables,
giving rise to a generalized Landau problem in
the reduced gravitational configuration space.

In the quantum matrix-valued case, the Hamiltonian
acts on the retained adiabatic multiplet through
the covariant momenta defined in
Eq.~(\ref{eq:projected_gravitational_momenta}).

For a constant inverse kinetic metric, the
Hermitian geometric contribution is
\begin{equation}
\widehat S_B
=
-\frac{\hbar}{2}M^{AB}
\left(
\widehat P_A\mathcal A_B
+\mathcal A_A\widehat P_B
\right)+
\frac{\hbar^2}{2}M^{AB}
\mathcal A_A\mathcal A_B.
\end{equation}

For a configuration-dependent kinetic metric,
the operator ordering must be specified together
with the physical inner product.

The complete projected Hamiltonian may additionally
contain the energy matrix of the retained fast
states, the Born--Huang potential, and corrections
to the kinetic metric. These contributions are
distinct from the vector Berry connection.

In what follows, we isolate the magnetic contribution
in order to investigate its consequences for the
collective gravitational spectrum. The quantum
equation introduced in Sec.~II.A now acquires
its effective realization in the infrared,
\begin{equation}
i\hbar\frac{\partial\psi}{\partial t_\infty}
=
\widehat Q_{\mathrm{RT}}^{\mathrm{BOB}}\psi.
\label{eq:asymptotic_BO_evolution}
\end{equation}
Here, the asymptotic charge incorporates the
geometric contribution induced by the
Born--Oppenheimer projection, while $\psi$
describes the adiabatically dressed gravitational
degrees of freedom.

Thus, the infrared reorganization modifies both
the quantum realization of the asymptotic charge
and the physical content of the gravitational
states, while preserving the Schr\"odinger
structure of asymptotic evolution.

The magnetic algebra emerging from this construction
is determined by the induced Berry curvature,
which we now calculate explicitly from the response
of the fast gravitational degrees of freedom to
slow metric deformations.

%%%%%%%%%%%%%%%%%%%%%%%%%%%%%%%%%%%%%%%%%%%%%%%%%%%%%%%%%%%%%%%%%%%
%%%%%%%%%%%%%%%%%%%%%%%%%%%%%%%%%%%%%%%%%%%%%%%%%%%%%%%%%%%%%%%%%%%

\section{Explicit calculation of the gravitational
Berry curvature}

We evaluate the curvature induced by the fast
Hamiltonian constructed in Sec.~II, considering
first the vacuum and subsequently an excited
gravitational multiplet.

For a regulated, real, positive quadratic Hamiltonian,
the nondegenerate vacuum can locally be chosen real
and normalized. Consequently,
\begin{equation}
\langle 0|\partial_A0\rangle=0,
\qquad
\mathcal F_{AB}^{(0)}=0.
\end{equation}
Reality, however, does not imply vanishing curvature
for a multidimensional excited spectral subspace.

Consider two independent real transverse-traceless
deformations with wave vector oriented along the
$x$ direction,
\begin{equation}
\begin{split}
e^{(1)}_{ij}(\mathbf x)
&=\mathrm{diag}(0,1,-1)\cos\kappa x,
\\
e^{(2)}_{ij}(\mathbf x)
&=\mathrm{diag}(0,1,-1)\sin\kappa x.
\end{split}
\end{equation}

These deformations define a two-dimensional subspace
of the slow gravitational configuration space,
\begin{equation}
\gamma_{ij}
=
Q^1e^{(1)}_{ij}
+
Q^2e^{(2)}_{ij},
\end{equation}
so that the slow metric is
\begin{equation}
G_{ij}
=
\delta_{ij}+\epsilon\gamma_{ij}.
\end{equation}

Since both deformations are traceless,
\begin{equation}
\sqrt G=1+O(\epsilon^2),
\qquad
G^{ij}=\delta^{ij}-\epsilon\gamma^{ij}
+O(\epsilon^2).
\end{equation}

In units $c=1$, the principal-symbol Hamiltonian
for each fast polarization becomes, to first order
in $\epsilon$,
\begin{equation}
H_f
=
\frac{1}{2}
\int d^3x
\left[
p^2+(\nabla h)^2
-\epsilon\gamma^{ij}\partial_i h\partial_j h
\right].
\label{eq:fast_TT_deformation}
\end{equation}

Assuming periodic boundary conditions in a regulating
volume, integration by parts gives
\begin{equation}
\int d^3x\,(\nabla h)^2
=
-\int d^3x\,h\nabla^2h,
\end{equation}
and
\begin{equation}
\begin{split}
-\int d^3x\,
\gamma^{ij}\partial_i h\partial_j h
=
\int d^3x\,
h\partial_i
\left(\gamma^{ij}\partial_j h\right).
\end{split}
\end{equation}

Thus,
\begin{equation}
H_f
=
\frac{1}{2}
\int d^3x
\left(p^2+hKh\right),
\label{eq:fast_stiffness_hamiltonian}
\end{equation}
where the stiffness operator is
\begin{equation}
K
=
-\nabla^2+\epsilon Q^AW_A
+O(\epsilon^2),
\label{eq:stiffness_operator}
\end{equation}
with
\begin{equation}
W_A
=
\partial_i
\left(e^{(A)ij}\partial_j\right).
\end{equation}

For the transverse-traceless deformations considered
above, the operators $W_A$ reduce to
\begin{equation}
\begin{split}
W_1&=
\cos\kappa x
\left(\partial_y^2-\partial_z^2\right),
\\
W_2&=
\sin\kappa x
\left(\partial_y^2-\partial_z^2\right).
\end{split}
\label{eq:deformation_operators}
\end{equation}

Introducing the normalized Fourier basis
\begin{equation}
\langle\mathbf x|\mathbf k\rangle
=
\frac{1}{\sqrt V}
e^{i\mathbf k\cdot\mathbf x},
\end{equation}
and defining
\begin{equation}
d=k_y^2-k_z^2,
\end{equation}
we obtain the matrix elements
\begin{equation}
(W_1)_{\mathbf p\mathbf k}
=
-\frac{d}{2}
\left(
\delta_{\mathbf p,\mathbf k+\kappa\hat{\mathbf x}}
+
\delta_{\mathbf p,\mathbf k-\kappa\hat{\mathbf x}}
\right),
\end{equation}
and
\begin{equation}
(W_2)_{\mathbf p\mathbf k}
=
\frac{id}{2}
\left(
\delta_{\mathbf p,\mathbf k+\kappa\hat{\mathbf x}}
-
\delta_{\mathbf p,\mathbf k-\kappa\hat{\mathbf x}}
\right).
\end{equation}

The slow deformations therefore couple fast modes
whose momenta differ by $\pm\kappa\hat{\mathbf x}$.
The relative phase between the two deformation
operators is responsible for the antisymmetric
contribution to the Berry curvature.

Let $P$ denote the spectral projector onto a retained
multiplet of normal modes satisfying
\begin{equation}
K(Q)|u_a(Q)\rangle
=
\omega_a^2(Q)|u_a(Q)\rangle.
\end{equation}

At the origin of the slow configuration space,
assume that the retained modes have a common
frequency $\omega_*$ and are separated from the
complementary spectral subspace.

Differentiating the spectral equation and projecting
onto a mode outside the retained subspace gives
\begin{equation}
\langle u_n|\partial_Au_a\rangle
=
\frac{
\langle u_n|\partial_AK|u_a\rangle
}{
\omega_*^2-\omega_n^2
},
\qquad n\notin P.
\end{equation}

Since
\begin{equation}
\left.\partial_AK\right|_{Q=0}
=
\epsilon W_A,
\end{equation}
the matrix-valued curvature is
\begin{equation}
\begin{split}
\mathcal F_{AB}^{ab}
=
i\epsilon^2
\sum_{n\notin P}
\frac{
(W_A)_{an}(W_B)_{nb}
-
(W_B)_{an}(W_A)_{nb}
}{
(\omega_*^2-\omega_n^2)^2
}.
\end{split}
\label{eq:gravitational_spectral_curvature}
\end{equation}

This expression also follows from the Fock-space
representation of the quadratic Hamiltonian.
For a one-excitation multiplet, the deformation
operator generates intermediate one- and
three-excitation contributions. Their connected
frequency denominators combine according to
\begin{equation}
\begin{split}
\frac{1}{4\omega_*\omega_n}
\left[
\frac{1}{(\omega_*-\omega_n)^2}
-
\frac{1}{(\omega_*+\omega_n)^2}
\right]
=
\frac{1}{(\omega_*^2-\omega_n^2)^2}.
\end{split}
\end{equation}

The vacuum contribution vanishes because the
nondegenerate ground state is real. Hence
Eq.~(\ref{eq:gravitational_spectral_curvature})
determines the curvature associated with the
retained one-excitation multiplet.

For a Fourier mode $\mathbf k$, the only intermediate
momenta contributing to the diagonal matrix element
at this order are
\begin{equation}
\mathbf k_\pm
=
\mathbf k\pm\kappa\hat{\mathbf x}.
\end{equation}

Their squared-frequency differences are
\begin{equation}
\omega_{\mathbf k_\pm}^2-\omega_{\mathbf k}^2
=
\kappa^2\pm2\kappa k_x.
\end{equation}

Substitution into
Eq.~(\ref{eq:gravitational_spectral_curvature})
yields
\begin{equation}
\begin{split}
\mathcal F_{12}^{\mathbf k\mathbf k}
=
\frac{\epsilon^2(k_y^2-k_z^2)^2}{2}
\left[
\frac{1}{(\kappa^2+2\kappa k_x)^2}
-
\frac{1}{(\kappa^2-2\kappa k_x)^2}
\right].
\end{split}
\label{eq:gravitational_curvature_general}
\end{equation}

In particular, for
\begin{equation}
\mathbf k=(\kappa,\kappa,0),
\end{equation}
the intermediate momenta are
\begin{equation}
\mathbf k_+=(2\kappa,\kappa,0),
\qquad
\mathbf k_-=(0,\kappa,0),
\end{equation}
with squared frequencies
\begin{equation}
\omega_*^2=2\kappa^2,
\qquad
\omega_+^2=5\kappa^2,
\qquad
\omega_-^2=\kappa^2.
\end{equation}

The corresponding curvature is therefore
\begin{equation}
\mathcal F_{12}^{\mathbf k\mathbf k}
=
\frac{\epsilon^2}{2}
\left(\frac{1}{9}-1\right)
=
-\frac{4\epsilon^2}{9}.
\label{eq:explicit_gravitational_curvature}
\end{equation}

Equation~(\ref{eq:gravitational_curvature_general})
also shows that momentum inversion reverses the
sign of the curvature,
\begin{equation}
\mathcal F_{12}^{-\mathbf k,-\mathbf k}
=
-\mathcal F_{12}^{\mathbf k,\mathbf k}.
\end{equation}

The deformation operators preserve the transverse
momentum components $(k_y,k_z)$. Consequently,
the sectors containing $\mathbf k$ and $-\mathbf k$
do not mix in the present principal-symbol
approximation for the chosen momenta.

Restricting the curvature to these two sectors,
in the ordered basis
$\{|\mathbf k\rangle,|-\mathbf k\rangle\}$,
we obtain
\begin{equation}
\mathcal F_{12}
=
-B\sigma_3,
\qquad
B=\frac{4\epsilon^2}{9}.
\label{eq:gravitational_chromomagnetic_curvature}
\end{equation}

The projected gravitational momenta consequently
satisfy
\begin{equation}
[\Pi_1,\Pi_2]
=
-i\hbar^2B\sigma_3.
\label{eq:induced_chromomagnetic_algebra}
\end{equation}

The calculation demonstrates that the adiabatic
geometry of an excited gravitational multiplet
can generate two conjugate chromomagnetic sectors
with nonzero and opposite curvatures, despite
the vanishing trace of the curvature matrix.

This local result is obtained within a regulated
principal-symbol approximation. Additional coupled
degenerate modes must be included in the retained
spectral subspace, and the validity of the
adiabatic separation requires an independent
analysis of the gravitational scales.

We now investigate the holonomies and global
topological properties associated with these
two conjugate sectors.

%%%%%%%%%%%%%%%%%%%%%%%%%%%%%%%%%%%%%%%%%%%%%%%%%%%%%%%%%%%%%%%%%%%%%%%%%%%%%%%%%%%%%%%%%%%%%%%%%%%%%%%%%%%%%%%%%%%%%%%%%%%%%%%%%%%%%%%%%%%
%%%%%%%%%%%%%%%%%%%%%%%%%%%%%%%%%%%%%%%%%%%%%%%%%%%%%%%%%%%%%%%%%%%%%%%%%%%%%%%%%%%%%%%%%%%%%%%%%%%%%%%%%%%%%%%%%%%%%%%%%%%%%%%%%%%%%%%%%%
%%%%%%%%%%%%%%%%%%%%%%%%%%%%%%%%%%%%%%%%%%%%%%%%%%%%%%%%%%%%%%%%%%%%%%%%%%%%%%%%%%%%%%%%%%%%%%%%%%%%%%%%%%%%%%%%%%%%%%%%%%%%%%%%%%%%%%%%%%%

\section{Chromomagnetic geometry and topological sectors}

The algebra derived in Sec.~III has the mathematical
structure investigated in Ref.~\cite{GamboaMendez} in the context
of continuous topological insulators. We exploit
this algebraic correspondence to investigate the
gravitational adiabatic bundle, distinguishing
the local geometry induced by the adiabatic
projection from its global topological properties.

\subsection{Chromomagnetic realizations and holonomies}

A diagonal realization of the magnetic algebra
(\ref{eq:induced_chromomagnetic_algebra})
is provided by the connection
\begin{equation}
\mathcal A_1=\frac{B}{2}Q^2\sigma_3,
\qquad
\mathcal A_2=-\frac{B}{2}Q^1\sigma_3.
\label{eq:diagonal_connection}
\end{equation}
This connection reproduces the curvature
(\ref{eq:gravitational_chromomagnetic_curvature})
and is reducible to two Abelian sectors
characterized by opposite curvatures.

An alternative realization is given by the constant
non-Abelian connection
\begin{equation}
\mathcal A_1=\alpha\sigma_2,
\qquad
\mathcal A_2=\alpha\sigma_1,
\qquad
\alpha=\sqrt{\frac{B}{2}}.
\label{eq:nonabelian_connection}
\end{equation}
In this case, the curvature originates entirely
from the commutator of the connection components,
\begin{equation}
\mathcal F_{12}
=
-i[\mathcal A_1,\mathcal A_2]
=
-B\sigma_3.
\end{equation}

Despite possessing the same pointwise curvature,
the two connections are not gauge equivalent.
To establish this distinction, consider the
covariant derivative
\begin{equation}
D_A\mathcal F_{12}
=
\partial_A\mathcal F_{12}
-i[\mathcal A_A,\mathcal F_{12}].
\end{equation}
For the diagonal realization,
\begin{equation}
D_A\mathcal F_{12}=0,
\end{equation}
whereas for the constant non-Abelian connection,
\begin{equation}
D_1\mathcal F_{12}=-2\alpha B\sigma_1,
\qquad
D_2\mathcal F_{12}=2\alpha B\sigma_2.
\end{equation}
Since the covariant derivative transforms
homogeneously under gauge transformations,
its vanishing is a gauge-invariant property.

The inequivalence is also manifested in the
holonomy
\begin{equation}
U(C)
=
\mathcal P\exp
\left(
i\oint_C\mathcal A_A\,dQ^A
\right).
\label{eq:gravitational_holonomy}
\end{equation}
For a counterclockwise rectangular contour with
sides $L_1$ and $L_2$, the diagonal connection gives
\begin{equation}
U_{\mathrm D}(C)
=
\exp(-iBL_1L_2\sigma_3),
\end{equation}
and hence
\begin{equation}
\frac{1}{2}\mathrm{Tr}\,U_{\mathrm D}(C)
=
\cos(BL_1L_2).
\label{eq:diagonal_holonomy}
\end{equation}
For the constant non-Abelian connection,
\begin{equation}
\frac{1}{2}\mathrm{Tr}\,U_{\mathrm{NA}}(C)
=
1-2\sin^2(\alpha L_1)\sin^2(\alpha L_2).
\label{eq:nonabelian_holonomy}
\end{equation}

Both expressions reduce, for infinitesimal
rectangular contours, to
\begin{equation}
\frac{1}{2}\mathrm{Tr}\,U(C)
=
1-\frac{B^2S^2}{2}+\cdots,
\qquad
S=L_1L_2.
\end{equation}
For finite contours, however, the holonomies are
generally different. The local magnetic algebra
therefore does not uniquely determine the geometric
transport of the gravitational states.

This distinction also affects the collective
dynamics. For an isotropic kinetic metric with
effective inertia $I$, the constant non-Abelian
connection gives
\begin{equation}
H_{\mathrm{kin}}
=
\frac{p_1^2+p_2^2}{2I}
-\frac{\hbar\alpha}{I}
(p_1\sigma_2+p_2\sigma_1)
+\frac{\hbar^2\alpha^2}{I}.
\label{eq:nonabelian_kinetic_hamiltonian}
\end{equation}
The interaction linear in the momenta has the
structure of a spin-orbit coupling in the reduced
gravitational configuration space.

The calculation of Sec.~III establishes the local
curvature. Since a real, oriented, isolated doublet
admits locally an $SO(2)$ description, we shall
concentrate on the diagonal realization, in which
the two conjugate chromomagnetic sectors can be
treated independently.

\subsection{Quantization of the gravitational Berry flux}

Let $\Sigma$ be a closed oriented two-dimensional
cycle in the reduced gravitational configuration
space on which the adiabatic bundle admits a
global decomposition
\begin{equation}
\mathcal E|_\Sigma
=
\mathcal L_+\oplus\mathcal L_-,
\label{eq:gravitational_bundle_decomposition}
\end{equation}
where $\mathcal L_s$, with $s=\pm1$, denotes the
line bundle associated with each diagonal sector.

The corresponding curvature two-forms are
\begin{equation}
\mathcal F^{(s)}
=
\frac{1}{2}
\mathcal F_{AB}^{(s)}
\,dQ^A\wedge dQ^B.
\end{equation}
The first Chern numbers are
\begin{equation}
C_s
=
\frac{1}{2\pi}
\int_\Sigma\mathcal F^{(s)}
\in\mathbb Z.
\label{eq:gravitational_chern_numbers}
\end{equation}
Consequently, the Berry flux is quantized,
\begin{equation}
\Phi_s
=
\int_\Sigma\mathcal F^{(s)}
=
2\pi C_s.
\label{eq:gravitational_flux_quantization}
\end{equation}

For conjugate chromomagnetic sectors,
\begin{equation}
\mathcal F^{(+)}=-\mathcal F^{(-)},
\qquad
C_++C_-=0.
\end{equation}
Although the total first Chern number vanishes,
the individual line bundles may be topologically
nontrivial. Following Ref.~\cite{GamboaMendez}, we introduce
the pseudospin Chern number
\begin{equation}
C_{\mathrm{spin}}
=
\frac{C_+-C_-}{2}.
\label{eq:gravitational_spin_chern_number}
\end{equation}

For the diagonal realization, the curvature
two-form is locally
\begin{equation}
\mathcal F^{(s)}
=
-sB\,dQ^1\wedge dQ^2.
\end{equation}
If this curvature admits a uniform global
realization on a compact cycle of configuration-space
area $S$, the corresponding flux is
\begin{equation}
\Phi_s=-sBS.
\end{equation}
Equation~(\ref{eq:gravitational_flux_quantization})
then implies
\begin{equation}
B_NS=2\pi N,
\qquad
N=0,1,2,\ldots,
\end{equation}
so that
\begin{equation}
B_N=\frac{2\pi N}{S},
\qquad
C_s=-sN.
\label{eq:quantized_gravitational_curvature}
\end{equation}
In this orientation,
\begin{equation}
C_{\mathrm{spin}}=-N.
\end{equation}

The quantized quantity is the integrated Berry
curvature rather than its local magnitude.
For nonzero Chern numbers, the connection must
be defined on overlapping coordinate patches
with appropriate gauge transition functions.
The existence of suitable compact cycles in the
physical gravitational configuration space is
the global condition required for this
quantization.

\subsection{Pseudospin Hall geometry and infrared sectors}

The opposite curvatures of the diagonal sectors
imply opposite transverse geometric responses.
In the basis in which the curvature is diagonal,
\begin{equation}
\mathrm{Tr}\,\mathcal F_{12}=0,
\qquad
\mathrm{Tr}(\sigma_3\mathcal F_{12})=-2B.
\label{eq:pseudospin_curvature}
\end{equation}

The dynamical content of this structure follows
from the collective Lagrangian in each sector
$s=\pm1$,
\begin{equation}
L_s
=
\frac{I}{2}\dot Q^A\dot Q^A
+\hbar\mathcal A_A^{(s)}\dot Q^A
-V(Q).
\end{equation}
The corresponding equations of motion are
\begin{equation}
I\ddot Q^A
=
-\partial_A V
+\hbar\mathcal F_{AB}^{(s)}\dot Q^B.
\label{eq:geometric_transverse_force}
\end{equation}
Using
\begin{equation}
\mathcal F_{AB}^{(s)}
=
-sB\varepsilon_{AB},
\qquad
\varepsilon_{12}=1,
\end{equation}
we obtain the transverse geometric force
\begin{equation}
f_A^{(s)}
=
-s\hbar B\varepsilon_{AB}\dot Q^B.
\end{equation}

For a given collective velocity, the two sectors
experience transverse forces of equal magnitude
and opposite sign. This is the configuration-space
counterpart of the pseudospin Hall geometry
investigated in Ref.~\cite{GamboaMendez}.

The pseudospin label characterizes the internal
structure of the adiabatic gravitational multiplet
and is not identified here with graviton helicity.

The global organization of dressed gravitational
states was investigated in Ref.~\cite{GamboaTapia}.
If the topological labels are preserved by the
physical asymptotic observable algebra, the
infrared Hilbert space decomposes as
\begin{equation}
\mathcal H_{\mathrm{IR}}
=
\bigoplus_N\mathcal H_N.
\label{eq:gravitational_superselection}
\end{equation}
Physical observables then satisfy
\begin{equation}
\langle\Psi_N|
\widehat{\mathcal O}_{\mathrm{IR}}
|\Psi_{N'}\rangle
=
0,
\qquad
N\neq N'.
\end{equation}
Under this condition, the quantized flux labels
define gravitational superselection sectors.

\subsection{Factorization of the chromomagnetic
kinetic Hamiltonian}

Following Ref.~\cite{GamboaMendez}, we introduce the
operators
\begin{equation}
D=\Pi_1+i\Pi_2,
\qquad
D^\dagger=\Pi_1-i\Pi_2.
\end{equation}
Using the magnetic algebra
(\ref{eq:induced_chromomagnetic_algebra}),
we obtain
\begin{equation}
D^\dagger D
=
\Pi_1^2+\Pi_2^2+\hbar^2B\sigma_3,
\end{equation}
and
\begin{equation}
DD^\dagger
=
\Pi_1^2+\Pi_2^2-\hbar^2B\sigma_3.
\end{equation}

The corresponding partner Hamiltonians are
\begin{equation}
H_1=\frac{1}{2I}D^\dagger D,
\qquad
H_2=\frac{1}{2I}DD^\dagger,
\end{equation}
or, equivalently,
\begin{equation}
H_{1,2}
=
\frac{1}{2I}
\left(
\Pi_1^2+\Pi_2^2
\pm\hbar^2B\sigma_3
\right).
\label{eq:gravitational_partner_hamiltonians}
\end{equation}
Both operators are positive semidefinite and
constitute a supersymmetric factorization of the
chromomagnetic kinetic sector.

Their zero modes satisfy
\begin{equation}
D\psi_1=0,
\qquad
D^\dagger\psi_2=0.
\end{equation}
Introducing the complex coordinate
\begin{equation}
z=Q^1+iQ^2,
\end{equation}
the diagonal connection gives, in a sector $s$,
\begin{equation}
D_s
=
-2i\hbar
\left(
\partial_{\bar z}-\frac{sB}{4}z
\right),
\end{equation}
and
\begin{equation}
D_s^\dagger
=
-2i\hbar
\left(
\partial_z+\frac{sB}{4}\bar z
\right).
\end{equation}

For $B>0$, the normalizable zero modes on the
plane are therefore of the form
\begin{equation}
\psi_{1,-}(z,\bar z)
=
f(z)\exp
\left(-\frac{B}{4}|z|^2\right),
\end{equation}
and
\begin{equation}
\psi_{2,+}(z,\bar z)
=
g(\bar z)\exp
\left(-\frac{B}{4}|z|^2\right),
\end{equation}
where $f$ and $g$ are holomorphic and
antiholomorphic functions, respectively, subject
to normalizability.

On compact cycles admitting an appropriate
elliptic realization, the difference between
the dimensions of the corresponding zero-mode
spaces defines the index
\begin{equation}
\mathrm{ind}(D_s)
=
\dim\ker D_s-\dim\ker D_s^\dagger.
\end{equation}
The Atiyah--Singer index theorem relates this
quantity to the topological data associated
with the elliptic operator
\cite{AtiyahSinger}.
Its connection with the zero-mode structure
of supersymmetric quantum mechanics is discussed
in Refs.~\cite{WittenMorse,AlvarezGaume}.

Having established the geometric structure of
the chromomagnetic sectors, we now investigate
their collective excitation spectrum, which does
not require the existence of nontrivial global
topological invariants.
%%%%%%%%%%%%%%%%%%%%%%%%%%%%%%%%%%%%%%%%%%%%%%%%%%%%%%%%%%%%%%%%%%%%%%%%%%%%%%%%%%%%%%%%%%%%%%%%%%%%%%%%%%%%%%%%%%%%%%%%%%%%%%%%%%%%%%%%%%%
%%%%%%%%%%%%%%%%%%%%%%%%%%%%%%%%%%%%%%%%%%%%%%%%%%%%%%%%%%%%%%%%%%%%%%%%%%%%%%%%%%%%%%%%%%%%%%%%%%%%%%%%%%%%%%%%%%%%%%%%%%%%%%%%%%%%%%%%%%
%%%%%%%%%%%%%%%%%%%%%%%%%%%%%%%%%%%%%%%%%%%%%%%%%%%%%%%%%%%%%%%%%%%%%%%%%%%%%%%%%%%%%%%%%%%%%%%%%%%%%%%%%%%%%%%%%%%%%%%%%%%%%%%%%%%%%%%%%%%

\section{Collective Hamiltonian and spectrum}

The collective dynamics follows from the quadratic
expansion of the projected asymptotic charge around
a stationary gravitational configuration. We determine
its excitation spectrum in the diagonal chromomagnetic
realization introduced in Sec.~IV.

\subsection{Collective Hamiltonian}

Subtracting the reference energy, the quadratic
collective Hamiltonian takes the form
\begin{equation}
H_{\mathrm{IR}}
=
\frac{1}{2}\Pi_A M^{AB}\Pi_B
+
\frac{1}{2}Q^A K_{AB}Q^B,
\label{eq:collective_hamiltonian}
\end{equation}
where the inverse kinetic kernel
\begin{equation}
M^{AB}
=
\mathcal G_{\mathrm{red}}^{AB}
+
\Delta\mathcal G_{\mathrm{BO}}^{AB}
\label{eq:collective_kinetic_kernel}
\end{equation}
is inherited from the reduced gravitational
supermetric and may include adiabatic corrections.
The stiffness kernel $K_{AB}$ contains the quadratic
contributions to the effective potential, including
possible scalar geometric corrections.

For a constant, symmetric, and positive kinetic
kernel, we introduce the normalized variables
\begin{equation}
Q=M^{1/2}q,
\qquad
\widetilde{\Pi}=M^{1/2}\Pi,
\label{eq:kinetic_normalization}
\end{equation}
so that
\begin{equation}
H_{\mathrm{IR}}
=
\frac{1}{2}\widetilde{\Pi}^{T}\widetilde{\Pi}
+
\frac{1}{2}q^{T}\widetilde Kq,
\end{equation}
with
\begin{equation}
\widetilde K=M^{1/2}KM^{1/2},
\qquad
\widetilde{\mathcal F}
=
M^{1/2}\mathcal F M^{1/2}.
\label{eq:normalized_geometric_kernels}
\end{equation}

Omitting the tildes, the equations of motion in a
diagonal sector with constant curvature become
\begin{equation}
\ddot q_A
-\hbar\mathcal F_{AB}\dot q_B
+K_{AB}q_B=0.
\label{eq:collective_equations_motion}
\end{equation}
For normal modes proportional to
$\exp(-i\omega t_\infty)$, the corresponding
spectral condition is
\begin{equation}
\det\left[
-\omega^2\mathbf 1
+i\hbar\omega\mathcal F(\mathbf k)
+K(\mathbf k)
\right]=0.
\label{eq:collective_spectral_condition}
\end{equation}

The induced curvature thus enters directly into
the collective gravitational spectrum through
the term linear in the frequency.

\subsection{Collective excitation spectrum}

Consider an isotropic two-dimensional collective
block with effective inertia $I>0$ and stiffness
frequency $\Omega(\mathbf k)$. Using the diagonal
connection (\ref{eq:diagonal_connection}), the
Hamiltonian becomes
\begin{equation}
H=
\frac{\Pi_1^2+\Pi_2^2}{2I}
+
\frac{I}{2}\Omega^2r^2,
\end{equation}
where
\begin{equation}
r^2=(Q^1)^2+(Q^2)^2.
\end{equation}

Introducing the magnetic frequency
\begin{equation}
b=\frac{\hbar B}{I},
\qquad B\geq0,
\label{eq:magnetic_frequency}
\end{equation}
we obtain
\begin{equation}
H=
\frac{p_1^2+p_2^2}{2I}
+
\frac{I}{2}
\left(\Omega^2+\frac{b^2}{4}\right)r^2
+
\frac{b}{2}L_z\sigma_3,
\label{eq:diagonal_collective_hamiltonian}
\end{equation}
with
\begin{equation}
L_z=Q^1p_2-Q^2p_1.
\end{equation}

The polar coordinates refer to the collective
gravitational configuration space rather than
physical spacetime. Defining
\begin{equation}
\nu=\sqrt{\Omega^2+\frac{b^2}{4}},
\end{equation}
the energy eigenvalues are
\begin{equation}
E_{nms}
=
\hbar\nu(2n+|m|+1)
+
\frac{s\hbar b}{2}m,
\label{eq:collective_energy_eigenvalues}
\end{equation}
where $n=0,1,2,\ldots$, $m\in\mathbb Z$, and
$s=\pm1$ labels the conjugate chromomagnetic
sectors.

The elementary excitation frequencies are
\begin{equation}
\omega_\pm(\mathbf k)
=
\sqrt{\Omega^2(\mathbf k)+\frac{b^2}{4}}
\pm\frac{b}{2}.
\label{eq:collective_dispersion}
\end{equation}

Both chromomagnetic sectors possess the same
frequency spectrum, but the association between
the two branches and the circular collective
modes is reversed under $s\to-s$.

Writing
\begin{equation}
\varepsilon_\pm(\mathbf k)
=
\hbar\omega_\pm(\mathbf k),
\end{equation}
we obtain the exact spectral identities
\begin{equation}
\varepsilon_+-\varepsilon_-=\hbar b,
\qquad
\varepsilon_+\varepsilon_-=\hbar^2\Omega^2.
\label{eq:collective_spectral_relations}
\end{equation}

The energy splitting is therefore determined
entirely by the magnetic frequency, independently
of the stiffness at fixed $b$.

For an anisotropic collective block with normalized
stiffness eigenvalues $\Omega_1^2$ and $\Omega_2^2$,
Eq.~(\ref{eq:collective_spectral_condition}) gives
\begin{equation}
\omega^4
-
(\Omega_1^2+\Omega_2^2+b^2)\omega^2
+
\Omega_1^2\Omega_2^2=0.
\end{equation}
The corresponding frequencies are
\begin{equation}
\omega_\pm^2
=
\frac{1}{2}
\left[
S\pm\sqrt{S^2-4\Omega_1^2\Omega_2^2}
\right],
\label{eq:anisotropic_collective_dispersion}
\end{equation}
where
\begin{equation}
S=\Omega_1^2+\Omega_2^2+b^2.
\end{equation}
The isotropic dispersion
(\ref{eq:collective_dispersion}) is recovered
for $\Omega_1=\Omega_2=\Omega$.

\subsection{Infrared behavior and characteristic energy scale}

The infrared behavior is governed by the relative
scaling of the stiffness and magnetic frequencies.
Consider first
\begin{equation}
\Omega(k)\sim c_{\mathrm{eff}}k,
\qquad
b(k)\longrightarrow b_0>0,
\label{eq:infrared_magnetic_limit}
\end{equation}
as $k=|\mathbf k|\to0$.

Expanding Eq.~(\ref{eq:collective_dispersion})
for $\Omega(k)\ll b(k)$ gives
\begin{equation}
\omega_+(k)
=
b(k)+\frac{\Omega^2(k)}{b(k)}
+
O\left(\frac{\Omega^4(k)}{b^3(k)}\right),
\end{equation}
and
\begin{equation}
\omega_-(k)
=
\frac{\Omega^2(k)}{b(k)}
+
O\left(\frac{\Omega^4(k)}{b^3(k)}\right).
\end{equation}

Consequently, the upper branch develops a gap,
\begin{equation}
\varepsilon_+(0)=\hbar b_0,
\label{eq:collective_gap}
\end{equation}
whereas the lower branch remains gapless with
quadratic dispersion,
\begin{equation}
\varepsilon_-(k)
=
\frac{\hbar c_{\mathrm{eff}}^2}{b_0}k^2
+o(k^2).
\label{eq:quadratic_infrared_dispersion}
\end{equation}

The characteristic infrared energy is therefore
\begin{equation}
E_B
=
\hbar b_0
=
\hbar^2\lim_{k\to0}\frac{B(k)}{I(k)}.
\label{eq:infrared_Berry_energy}
\end{equation}

This energy characterizes the collective
gravitational spectrum rather than a fundamental
graviton mass. For approximately constant
$b=b_0$, the crossover between the quadratic
and linear dispersion regimes occurs at
\begin{equation}
k_B\sim\frac{b_0}{c_{\mathrm{eff}}}.
\label{eq:infrared_crossover_momentum}
\end{equation}

More generally, suppose that
\begin{equation}
b(k)\sim\beta k^\zeta,
\qquad
\Omega(k)\sim c_{\mathrm{eff}}k,
\end{equation}
with $\beta>0$.

For $\zeta<1$, the magnetic contribution dominates
in the infrared, yielding
\begin{equation}
\varepsilon_+(k)\sim\hbar\beta k^\zeta,
\qquad
\varepsilon_-(k)
\sim
\frac{\hbar c_{\mathrm{eff}}^2}{\beta}
k^{2-\zeta}.
\label{eq:infrared_scaling_branches}
\end{equation}

The case $\zeta=0$ corresponds to the finite gap
and quadratic dispersion derived above.

For $\zeta=1$, both branches remain linear,
\begin{equation}
\varepsilon_\pm(k)
\sim
\hbar
\left(
\sqrt{c_{\mathrm{eff}}^2+\frac{\beta^2}{4}}
\pm\frac{\beta}{2}
\right)k.
\end{equation}

For $\zeta>1$, the magnetic contribution becomes
subleading and the original linear dispersion
is recovered at leading order,
\begin{equation}
\varepsilon_\pm(k)
\sim
\hbar c_{\mathrm{eff}}k.
\end{equation}

These regimes establish the possible infrared
scaling behaviors of the collective spectrum.
Their realization depends on the scale dependence
of the induced curvature and the kinetic kernel.

\subsection{Physical interpretation: graviton clouds}

The collective excitations originate from the
adiabatic reorganization of the fast gravitational
degrees of freedom. To characterize the structure
of the corresponding dressed states, introduce
the deformation operator
\begin{equation}
V_A
=
\left.
\frac{1}{\epsilon}
\frac{\partial H_f}{\partial Q^A}
\right|_{Q=0}.
\label{eq:fast_deformation_operator}
\end{equation}

In the reference Fock representation, this
quadratic operator contains contributions of
the form
\begin{equation}
a^\dagger a,
\qquad
a^\dagger a^\dagger,
\qquad
aa.
\end{equation}

An initially one-graviton state can therefore
acquire three-graviton components and, at higher
orders, components with larger odd occupation
numbers. The resulting dressed state is a
superposition of different occupation-number
sectors, without requiring a coherent state
or a large graviton occupation number.

Consider an initial state $|a\rangle$ belonging
to a fixed-number multiplet with occupation
number $N_a$. In a locally transported adiabatic
basis, first-order perturbation theory gives
\begin{equation}
|\chi_a(Q)\rangle
=
|a\rangle
+
\epsilon Q^A
\sum_{n\notin P}
\frac{|n\rangle\langle n|V_A|a\rangle}
{E_*-E_n}
+
O(\epsilon^2),
\label{eq:dressed_gravitational_state}
\end{equation}
where $P$ denotes the retained spectral projector
and $E_*$ is the unperturbed energy of the
multiplet.

After normalization, the leading correction to
the occupation number is
\begin{equation}
\Delta N_g
=
\epsilon^2Q^AQ^B
\sum_{n\notin P}
\frac{
(N_n-N_a)
\langle a|V_A|n\rangle
\langle n|V_B|a\rangle
}{
(E_n-E_*)^2
}
+
O(\epsilon^3).
\label{eq:graviton_cloud_occupation}
\end{equation}

This occupation number is defined relative to
the reference Fock representation and
characterizes the reorganization of the fast
sector.

The same transition matrix elements determine
the quantum geometric tensor
\begin{equation}
\mathcal Q_{AB}^{ab}
=
\langle\partial_A\chi_a|
(1-P)
|\partial_B\chi_b\rangle.
\label{eq:gravitational_quantum_geometric_tensor}
\end{equation}

At the origin of the slow configuration-space
chart,
\begin{equation}
\mathcal Q_{AB}^{ab}
=
\epsilon^2
\sum_{n\notin P}
\frac{
\langle a|V_A|n\rangle
\langle n|V_B|b\rangle
}{
(E_n-E_*)^2
}.
\label{eq:spectral_quantum_geometric_tensor}
\end{equation}

Its antisymmetric part determines the Berry
curvature,
\begin{equation}
\mathcal F_{AB}
=
i(\mathcal Q_{AB}-\mathcal Q_{BA}),
\label{eq:curvature_quantum_geometric_tensor}
\end{equation}
whereas, for a diagonal state, the quantum
metric is
\begin{equation}
g_{AB}^{(a)}
=
\mathrm{Re}\,\mathcal Q_{AB}^{aa}.
\label{eq:gravitational_quantum_metric}
\end{equation}

The quantum metric measures the variation of
the fast quantum states under slow gravitational
deformations and is distinct from the reduced
DeWitt supermetric governing the gravitational
kinetic energy.

Although the occupation number and the Berry
curvature originate from the same deformation
operators, they characterize different aspects
of the dressed state. Number-conserving
transitions can contribute to the curvature
without modifying the occupation number.

The term graviton cloud thus refers to the
quantum reorganization of the fast gravitational
sector accompanying a slow gravitational
configuration. Its geometric response modifies
the collective spectrum through the induced
Berry curvature.

The characteristic energy $E_B$ is determined
by the ratio between the induced curvature
and the effective gravitational inertia.
Its infrared behavior is therefore governed
by the relative renormalization of these
two quantities.
%%%%%%%%%%%%%%%%%%%%%%%%%%%%%%%%%%%%%%%%%%%%%%%%%%%%%%%%%%%%%%%%%%%%%%%%%%%%%%%%%%%%%%%%%%%%%%%%%%%%%%%%%%%%%%%%%%%%%%%%%%%%%%%%%%%%%%%%%%%
%%%%%%%%%%%%%%%%%%%%%%%%%%%%%%%%%%%%%%%%%%%%%%%%%%%%%%%%%%%%%%%%%%%%%%%%%%%%%%%%%%%%%%%%%%%%%%%%%%%%%%%%%%%%%%%%%%%%%%%%%%%%%%%%%%%%%%%%%%
%%%%%%%%%%%%%%%%%%%%%%%%%%%%%%%%%%%%%%%%%%%%%%%%%%%%%%%%%%%%%%%%%%%%%%%%%%%%%%%%%%%%%%%%%%%%%%%%%%%%%%%%%%%%%%%%%%%%%%%%%%%%%%%%%%%%%%%%%%%
\section{Infrared renormalization group}

The Born--Oppenheimer separation depends on the
scale at which the gravitational degrees of freedom
are resolved. Consequently, both the induced Berry
curvature and the effective kinetic kernel may
depend on this scale.

We formulate the renormalization-group evolution
of the collective spectrum and determine the
conditions under which a finite magnetic energy
scale can survive in the infrared \cite{GamboaRG}. The Hamiltonian
formulation of the renormalization group will
subsequently allow us to incorporate physical
observables as infrared boundary data.

\subsection{Scaling structure of the magnetic algebra}

The magnetic algebra
(\ref{eq:gravitational_magnetic_algebra})
is preserved under the canonical dilation
\begin{equation}
Q^{\prime A}=\lambda Q^A,
\qquad
\Pi'_A=\lambda^{-1}\Pi_A,
\end{equation}
provided that the curvature transforms as
\begin{equation}
\mathcal F'_{AB}(Q')
=
\lambda^{-2}\mathcal F_{AB}(Q).
\label{eq:curvature_scaling}
\end{equation}

The corresponding transformation of the connection,
\begin{equation}
\mathcal A'_A(Q')
=
\lambda^{-1}\mathcal A_A(Q),
\end{equation}
preserves the geometric transport along
corresponding paths.

For an isotropic collective block, the kinetic
and stiffness parameters transform according to
\begin{equation}
I'=\lambda^{-2}I,
\qquad
K'=\lambda^{-2}K.
\end{equation}

Consequently, the magnetic frequency
\begin{equation}
b'=\frac{\hbar B'}{I'}
=\frac{\hbar B}{I}=b
\end{equation}
is invariant under this canonical transformation.

The magnetic algebra thus provides a natural
scaling structure in configuration space.
The dynamical renormalization-group evolution,
however, results from changing the separation
scale between the fast and slow gravitational
degrees of freedom. It may therefore modify
the ratio $B/I$.

\subsection{Renormalization of the collective branches}

Let $\Lambda$ denote the scale separating the
fast and slow gravitational sectors, and introduce
the logarithmic parameter
\begin{equation}
\tau=\ln\left(\frac{\Lambda}{\Lambda_0}\right).
\label{eq:RG_parameter}
\end{equation}

The collective energies can be parameterized as
\begin{equation}
\varepsilon_\pm(k,\Lambda)
=
\hbar ck F_\pm(k,\Lambda),
\label{eq:RG_collective_energies}
\end{equation}
where, according to
Eq.~(\ref{eq:collective_dispersion}),
\begin{equation}
F_\pm=D\pm\frac{u}{2},
\qquad
D=\sqrt{Z+\frac{u^2}{4}},
\label{eq:RG_dispersion_functions}
\end{equation}
with
\begin{equation}
Z(k,\Lambda)
=
\frac{\Omega^2(k,\Lambda)}{c^2k^2},
\qquad
u(k,\Lambda)
=
\frac{b(k,\Lambda)}{ck}.
\label{eq:RG_dimensionless_parameters}
\end{equation}

The dimensionless stiffness factor $Z$ incorporates
the effective kinetic and potential kernels,
whereas $u$ characterizes the magnetic contribution.

The two dispersion functions satisfy
\begin{equation}
F_+F_-=Z,
\qquad
F_+-F_-=u.
\label{eq:RG_branch_identities}
\end{equation}

These identities constrain the scale dependence
of the two collective branches.

At fixed physical wave number $k$, define
\begin{equation}
\beta_Z=\frac{\partial Z}{\partial\tau},
\qquad
\beta_u=\frac{\partial u}{\partial\tau}.
\label{eq:RG_beta_functions}
\end{equation}

The logarithmic scaling exponents are
\begin{equation}
\gamma_\pm
=
\frac{\partial\ln F_\pm}{\partial\tau}.
\label{eq:RG_anomalous_exponents}
\end{equation}

Differentiating
Eq.~(\ref{eq:RG_dispersion_functions})
gives
\begin{equation}
\gamma_\pm
=
\frac{\beta_Z}{2Z}
\pm
\frac{
\beta_u-u\beta_Z/(2Z)
}{
\sqrt{4Z+u^2}
}.
\label{eq:RG_exponents_explicit}
\end{equation}

Consequently,
\begin{equation}
\gamma_++\gamma_-=\frac{\beta_Z}{Z},
\label{eq:RG_exponent_constraint}
\end{equation}
and
\begin{equation}
\gamma_+-\gamma_-
=
\frac{
2\beta_u-u\beta_Z/Z
}{
\sqrt{4Z+u^2}
}.
\end{equation}

At a fixed point of the stiffness factor,
\begin{equation}
Z=Z_*,
\qquad
\beta_Z=0,
\label{eq:RG_stiffness_fixed_point}
\end{equation}
the anomalous exponents become opposite,
\begin{equation}
\gamma_+=-\gamma_-
=
\frac{\beta_u}{\sqrt{4Z_*+u^2}}.
\label{eq:RG_opposite_exponents}
\end{equation}

Thus, the enhancement of one dispersion function
is accompanied by the suppression of the other.
Their product remains invariant along the flow.

\subsection{Infrared scaling solutions}

Consider a trajectory on the fixed-point
subspace (\ref{eq:RG_stiffness_fixed_point}),
with magnetic frequency
\begin{equation}
b(\Lambda)=\xi c\Lambda,
\qquad
\xi>0,
\label{eq:RG_magnetic_ansatz}
\end{equation}
where $\Lambda$ is expressed in inverse-length
units.

At fixed $k$,
\begin{equation}
u=\frac{\xi\Lambda}{k},
\qquad
\beta_u=u.
\end{equation}

Equation~(\ref{eq:RG_opposite_exponents})
then becomes
\begin{equation}
\gamma_\pm
=
\pm
\frac{\xi\Lambda/k}
{\sqrt{4Z_*+\xi^2\Lambda^2/k^2}}.
\label{eq:RG_explicit_scaling_exponents}
\end{equation}

The flow can be integrated explicitly,
\begin{equation}
\ln\left[
\frac{F_\pm(k,\Lambda)}
{F_\pm(k,\Lambda_0)}
\right]
=
\pm\operatorname{arsinh}
\left(\frac{\xi\Lambda}{2k\sqrt{Z_*}}\right)\mp\operatorname{arsinh}
\left(\frac{\xi\Lambda_0}{2k\sqrt{Z_*}}\right).
\label{eq:RG_integrated_flow}
\end{equation}

For a fixed nonzero dressing scale, the
deep infrared regime $k/\Lambda\rightarrow0$
gives
\begin{equation}
\gamma_\pm\longrightarrow\pm1.
\label{eq:RG_limiting_exponents}
\end{equation}

More generally, in a scaling regime characterized
by approximately constant and opposite exponents,
the scale-invariant solutions take the form
\begin{equation}
F_\pm(k,\Lambda)
=
C_\pm
\left(\frac{\Lambda}{k}\right)^{\pm\gamma},
\qquad
C_+C_-=Z_*,
\label{eq:RG_scaling_solutions}
\end{equation}
where $C_\pm$ are dimensionless constants.

The corresponding energies are
\begin{equation}
\varepsilon_\pm(k,\Lambda)
=
\hbar c C_\pm
\Lambda^{\pm\gamma}k^{1\mp\gamma}.
\label{eq:RG_energy_scaling}
\end{equation}

For the explicit trajectory
(\ref{eq:RG_magnetic_ansatz}), the limit
$\gamma=1$ gives
\begin{equation}
C_+=\xi,
\qquad
C_-=\frac{Z_*}{\xi}.
\end{equation}

Hence,
\begin{equation}
\varepsilon_+
\sim\hbar c\xi\Lambda,
\qquad
\varepsilon_-
\sim
\frac{\hbar cZ_*}{\xi\Lambda}k^2.
\label{eq:RG_deep_infrared_branches}
\end{equation}

The renormalization-group description therefore
reproduces the gapped and quadratic branches
derived in the preceding section.

The limits $k\rightarrow0$ at fixed $\Lambda$
and $\Lambda\rightarrow0$ at fixed $k$ describe
different physical regimes. In the latter limit,
the trajectory (\ref{eq:RG_magnetic_ansatz})
gives $u\rightarrow0$ and both branches recover
the same linear dispersion.

\subsection{Fixed points of the magnetic energy scale}

The magnetic energy scale at a given resolution
is
\begin{equation}
E_B(\Lambda)
=
\hbar b(\Lambda)
=
\hbar^2\frac{B(\Lambda)}{I(\Lambda)},
\label{eq:running_Berry_energy}
\end{equation}
where the possible dependence on the physical
wave number is left implicit.

Introducing
\begin{equation}
\beta_B=\frac{dB}{d\tau},
\qquad
\beta_I=\frac{dI}{d\tau},
\end{equation}
we obtain
\begin{equation}
\frac{dE_B}{d\tau}
=
E_B
\left(
\frac{\beta_B}{B}
-
\frac{\beta_I}{I}
\right),
\label{eq:RG_Berry_energy}
\end{equation}
for $B\neq0$.

A nonzero fixed point of the magnetic energy
scale requires
\begin{equation}
\frac{\beta_B}{B}
=
\frac{\beta_I}{I}.
\label{eq:RG_magnetic_fixed_point}
\end{equation}

This condition does not require the curvature
and the effective inertia to be separately
scale independent. Their ratio may remain
constant while both quantities continue to
evolve.

For example, if
\begin{equation}
B(\Lambda)
\sim
B_0
\left(\frac{\Lambda}{\Lambda_0}\right)^{\eta_B},
\end{equation}
and
\begin{equation}
I(\Lambda)
\sim
I_0
\left(\frac{\Lambda}{\Lambda_0}\right)^{\eta_I},
\end{equation}
then
\begin{equation}
E_B(\Lambda)
\sim
\frac{\hbar^2B_0}{I_0}
\left(\frac{\Lambda}{\Lambda_0}\right)^{
\eta_B-\eta_I}.
\label{eq:RG_energy_power_law}
\end{equation}

A finite nonzero infrared limit,
\begin{equation}
E_B^*
=
\lim_{\Lambda\rightarrow0}E_B(\Lambda),
\label{eq:RG_infrared_energy_fixed_point}
\end{equation}
is obtained in this scaling regime when
$\eta_B=\eta_I$.

The existence of such a fixed point is determined
by the relative renormalization of the two
geometric quantities. In particular, the
illustrative trajectory
(\ref{eq:RG_magnetic_ansatz}) approaches the
zero-energy fixed point rather than a nonzero
one.

The renormalization-group evolution is also
constrained by the global geometry discussed
in Sec.~IV. If the adiabatic line bundles and
their spectral isolation are preserved along
the flow, their Chern numbers satisfy
\begin{equation}
\frac{dC_s}{d\tau}=0.
\label{eq:RG_topological_invariance}
\end{equation}

Thus, the local Berry curvature can evolve
continuously within a fixed topological sector.

\subsection{Hamiltonian formulation and infrared
boundary conditions}

Following \cite{GamboaRG}, the renormalization-group
equations can be formulated as a canonical
dynamical system in the space of effective
parameters.

This formulation is particularly useful when
theoretical information is specified at a
reference ultraviolet scale, whereas physical
observables provide information at an infrared
scale.

Introducing auxiliary canonical momenta $p_Z$
and $p_u$, consider the action
\begin{equation}
S_{\mathrm{RG}}
=
\int_{\tau_U}^{\tau_I}
d\tau
\left[
p_Z\dot Z+p_u\dot u-H_{\mathrm{RG}}
\right]
+\mathcal B,
\label{eq:RG_canonical_action}
\end{equation}
where
\begin{equation}
H_{\mathrm{RG}}
=
p_Z\beta_Z+p_u\beta_u,
\label{eq:RG_Hamiltonian}
\end{equation}
and $\mathcal B$ is determined by the boundary
conditions.

The Hamilton equations are
\begin{equation}
\dot Z=\beta_Z,
\qquad
\dot u=\beta_u,
\end{equation}
and
\begin{equation}
\dot p_i
=
-p_j\frac{\partial\beta^j}{\partial g^i},
\qquad
g^i=(Z,u),
\label{eq:RG_auxiliary_momenta}
\end{equation}
where the dot denotes differentiation with
respect to $\tau$.

For the trajectory $\beta_Z=0$ and $\beta_u=u$,
the product $p_u u$ is conserved.

A canonical representation adapted to the
collective branches is obtained by introducing
\begin{equation}
X_\pm=\ln F_\pm.
\label{eq:RG_logarithmic_coordinates}
\end{equation}

Using Eq.~(\ref{eq:RG_branch_identities}),
the canonical one-form becomes
\begin{equation}
p_Z\,dZ+p_u\,du
=
P_+\,dX_++P_-\,dX_-,
\end{equation}
with
\begin{equation}
P_+=Zp_Z+F_+p_u,
\qquad
P_-=Zp_Z-F_-p_u.
\label{eq:RG_canonical_transformation}
\end{equation}

In these variables,
\begin{equation}
H_{\mathrm{RG}}
=
P_+\gamma_++P_-\gamma_-.
\label{eq:RG_branch_Hamiltonian}
\end{equation}

The anomalous exponents therefore determine
the canonical evolution of the logarithmic
dispersion functions.

Consider a regime with constant exponents,
\begin{equation}
\gamma_+=\gamma,
\qquad
\gamma_-=-\gamma.
\end{equation}

Defining $T=\tau_U-\tau_I>0$, the Hamilton
equations give
\begin{equation}
X_{\pm,I}=X_{\pm,U}\mp\gamma T,
\qquad
P_{\pm,I}=P_{\pm,U}.
\label{eq:RG_boundary_evolution}
\end{equation}

For fixed ultraviolet coordinates and fixed
infrared momenta, the appropriate boundary term
is
\begin{equation}
\mathcal B
=
-\sum_{s=\pm}P_{s,I}X_{s,I}.
\end{equation}

The corresponding on-shell action is
\begin{equation}
W
=
-\sum_{s=\pm}P_{s,I}X_{s,U}
+
\gamma T(P_{+,I}-P_{-,I}).
\label{eq:RG_on_shell_action}
\end{equation}

Alternatively, if the infrared boundary data
are encoded in a differentiable function
$\mathcal O_I(X_I)$, the boundary term
\begin{equation}
\mathcal B=-\mathcal O_I(X_I)
\end{equation}
implies
\begin{equation}
P_{s,I}
=
\frac{\partial\mathcal O_I}
{\partial X_{s,I}}.
\label{eq:RG_observable_boundary_condition}
\end{equation}

For example, choosing the collective excitation
energy in a given branch,
\begin{equation}
\mathcal O_I
=
\varepsilon_s
=
\hbar ck\exp(X_{s,I}),
\end{equation}
gives $P_{s,I}=\varepsilon_s$ and a vanishing
auxiliary momentum for the other branch.

Of particular interest is the magnetic energy
splitting,
\begin{equation}
E_B
=
\hbar ck
\left[
\exp(X_+)-\exp(X_-)
\right].
\label{eq:RG_energy_boundary_observable}
\end{equation}

An infrared determination of this quantity
constrains the admissible boundary values of
the two collective dispersion functions.

The Hamiltonian formulation thus provides a
framework for incorporating observational
information into the renormalization-group
problem. Its canonical variables describe
the evolution of effective parameters with
resolution scale, rather than the evolution
of gravitational states in physical time.

In the following sections, we investigate the
coupling of the collective branches to a
gravitational source and determine how their
characteristic magnetic energy scale can be
constrained by gravitational-wave observations.
%%%%%%%%%%%%%%%%%%%%%%%%%%%%%%%%%%%%%%%%%%%%%%%%%%%%%%%%%%%%%%%%%%%%%%%%%%%%%%%%%%%%%%%%%%%%%%%%%%%%%%%%%%%%%%%%%%%%%%%%%%%%%%%%%%%%%%%%%%%
%%%%%%%%%%%%%%%%%%%%%%%%%%%%%%%%%%%%%%%%%%%%%%%%%%%%%%%%%%%%%%%%%%%%%%%%%%%%%%%%%%%%%%%%%%%%%%%%%%%%%%%%%%%%%%%%%%%%%%%%%%%%%%%%%%%%%%%%%%
%%%%%%%%%%%%%%%%%%%%%%%%%%%%%%%%%%%%%%%%%%%%%%%%%%%%%%%%%%%%%%%%%%%%%%%%%%%%%%%%%%%%%%%%%%%%%%%%%%%%%%%%%%%%%%%%%%%%%%%%%%%%%%%%%%%%%%%%%%%
\section{Collective gravitational radiation}

The collective dispersion relations derived in
Sec.~V modify the radiative phase space available
to gravitational sources. We investigate this
effect for a circular binary, retaining the
leading quadrupole interaction and assuming
that the magnetic frequency $b$ is approximately
constant over the frequency range of interest.

The conservative orbital dynamics and the
radiative gravitational sector are treated
separately. The former determines the motion
of the source, whereas the latter incorporates
the geometry induced by the Born--Oppenheimer
projection.

\subsection{Quadrupole radiation and source dynamics}

Consider a binary with component masses $m_1$
and $m_2$, total mass $M$, and reduced mass $\mu$,
\begin{equation}
M=m_1+m_2,
\qquad
\mu=\frac{m_1m_2}{M}.
\end{equation}

At leading Newtonian order, the relative motion
in a circular orbit is described by
\begin{equation}
\mathbf r(t)
=
r(\cos\Omega_o t,\sin\Omega_o t,0),
\end{equation}
where
\begin{equation}
\Omega_o^2=\frac{G_NM}{r^3}.
\end{equation}

The trace-free mass quadrupole is
\begin{equation}
I_{ij}(t)
=
\mu\left(
r_i(t)r_j(t)-\frac{1}{3}\delta_{ij}r^2
\right),
\end{equation}
and its dominant radiative harmonic has
angular frequency
\begin{equation}
\omega_0=2\Omega_o.
\label{eq:quadrupole_frequency}
\end{equation}

For a conserved effective source, the
quadrupole approximation gives
\begin{equation}
\left[
\int d^3x\,T_{\mathrm{eff}}^{ij}
\right]^{\mathrm{TF}}
=
\frac{1}{2}\ddot I^{ij},
\end{equation}
where $\mathrm{TF}$ denotes the trace-free part
and
\begin{equation}
I^{ij}
=
\int d^3x\,T_{\mathrm{eff}}^{00}
\left(
x^i x^j-\frac{1}{3}\delta^{ij}r^2
\right)
\end{equation}
is the trace-free mass quadrupole moment.

The conventional quadrupole luminosity is
\begin{equation}
P_{\mathrm{GR}}
=
\frac{G_N}{5c^5}
\left\langle
\dddot I_{ij}\dddot I_{ij}
\right\rangle
=
\frac{32G_N}{5c^5}
\mu^2r^4\Omega_o^6.
\label{eq:GR_quadrupole_luminosity}
\end{equation}

This expression provides the reference
luminosity for determining the radiative
consequences of the induced Berry geometry.

\subsection{Coupling to the collective gravitational modes}

We assume that the projected interaction
between the binary and a diagonal collective
block retains the conventional linear
quadrupole structure.

In kinetically normalized coordinates, the
interaction Hamiltonian is
\begin{equation}
H_{\mathrm{int}}(t)
=
-\sum_{a=1}^{2}J_a(t)q_a,
\label{eq:collective_source_interaction}
\end{equation}
where $J_a$ denotes the projection of the
effective quadrupole source onto the collective
radiative coordinates.

For the dominant harmonic,
\begin{equation}
J_a(t)
=
J_a^{(0)}e^{-i\omega_0t}
+
J_a^{(0)*}e^{i\omega_0t}.
\end{equation}

Using the isotropic dispersion relation
(\ref{eq:collective_dispersion}), with
$\Omega(k)=ck$, we introduce
\begin{equation}
\nu_k=\sqrt{c^2k^2+\frac{b^2}{4}},
\qquad
\omega_\pm(k)=\nu_k\pm\frac{b}{2}.
\label{eq:radiative_collective_dispersion}
\end{equation}

The interaction induces transitions from the
collective vacuum to the one-excitation states
associated with the two branches. The normalized
coordinate matrix elements are
\begin{equation}
\langle1_\pm,\mathbf k|q_1|0\rangle
=
\sqrt{\frac{\hbar}{4\nu_k}},
\end{equation}
and
\begin{equation}
\langle1_\pm,\mathbf k|q_2|0\rangle
=
\pm i\sqrt{\frac{\hbar}{4\nu_k}},
\end{equation}
up to an exchange of the branch labels in the
conjugate chromomagnetic sector.

The corresponding transition matrix elements
are therefore
\begin{equation}
\mathcal M_\pm(\mathbf k)
=
-\sqrt{\frac{\hbar}{4\nu_k}}
\left(J_1^{(0)}\pm iJ_2^{(0)}\right).
\label{eq:collective_emission_amplitude}
\end{equation}

The modification of the emission amplitudes
is therefore a direct consequence of the
Berry-induced collective dynamics, through
both the normalization of the excitation states
and their dispersion relations.
These amplitudes provide the starting point
for the calculation of the radiated power.

\subsection{Modification of the quadrupole luminosity}

The power emitted into a collective branch
$s=\pm1$ follows from Fermi's golden rule,
\begin{equation}
P_s
=
\frac{2\pi}{\hbar}
\int\frac{d^3k}{(2\pi)^3}
\hbar\omega_s(k)
|\mathcal M_s(\mathbf k)|^2
\delta\left(
\hbar\omega_s(k)-\hbar\omega_0
\right).
\label{eq:collective_radiated_power}
\end{equation}

Separating the angular dependence of the source,
the radial emission factor is
\begin{equation}
R_s(\omega_0)
=
\int_0^\infty dk\,
\frac{k^2\omega_s(k)}{\nu_k}
\delta\left(\omega_s(k)-\omega_0\right).
\label{eq:radial_emission_factor}
\end{equation}

The factors $k^2$, $\omega_s(k)$, and
$\nu_k^{-1}$ originate, respectively, from
the density of states, the emitted energy,
and the normalization of the collective
matrix elements.

Energy conservation determines the emitted
wave number through
\begin{equation}
\omega_s(k_s)=\omega_0.
\end{equation}
Using Eq.~(\ref{eq:radiative_collective_dispersion}),
we obtain
\begin{equation}
k_s^2
=
\frac{\omega_0(\omega_0-sb)}{c^2},
\end{equation}
or
\begin{equation}
k_s
=
\frac{\omega_0}{c}
\sqrt{1-s\frac{b}{\omega_0}}.
\label{eq:collective_emission_wavenumbers}
\end{equation}

The upper branch admits propagating solutions
for $\omega_0>b$, whereas the lower branch
remains accessible at every positive source
frequency.

The group velocity is
\begin{equation}
v_{g,s}
=
\frac{d\omega_s}{dk}
=
\frac{c^2k}{\nu_k}.
\label{eq:collective_group_velocity}
\end{equation}
Consequently, evaluation of the delta function
in Eq.~(\ref{eq:radial_emission_factor}) gives
\begin{equation}
R_s(\omega_0)
=
\frac{\omega_0k_s}{c^2}.
\end{equation}

For $b=0$, the conventional radial factor is
\begin{equation}
R_{\mathrm{GR}}(\omega_0)
=
\frac{\omega_0^2}{c^3}.
\end{equation}
The relative modification of the radial
emission factor is therefore
\begin{equation}
\frac{R_s}{R_{\mathrm{GR}}}
=
\sqrt{1-s\frac{b}{\omega_0}},
\label{eq:relative_radial_emission}
\end{equation}
whenever the corresponding branch is accessible.

To specify the angular contribution, let
$w_\pm$ denote the normalized integrated
source weights,
\begin{equation}
w_++w_-=1.
\end{equation}

The collective luminosity can then be written as
\begin{equation}
\frac{P_{\mathrm{dress}}}{P_{\mathrm{GR}}}
=
w_+\sqrt{1-x}\,\Theta(1-x)
+
w_-\sqrt{1+x},
\label{eq:weighted_collective_luminosity}
\end{equation}
where the upper-branch contribution is understood
to vanish for $x>1$, and
\begin{equation}
x=\frac{b}{\omega_0}
=\frac{b}{2\Omega_o}.
\label{eq:radiative_magnetic_parameter}
\end{equation}

We shall consider a symmetric radiative
realization in which the integrated angular
weights of the two branches are equal,
\begin{equation}
w_+=w_-=\frac{1}{2}.
\label{eq:symmetric_radiative_weights}
\end{equation}

The total luminosity becomes
\begin{equation}
P_{\mathrm{dress}}
=
P_{\mathrm{GR}}\mathcal R(x),
\label{eq:dressed_quadrupole_luminosity}
\end{equation}
with
\begin{equation}
\mathcal R(x)
=
\begin{cases}
\displaystyle
\frac{\sqrt{1+x}+\sqrt{1-x}}{2},
&0\leq x\leq1,
\\[6pt]
\displaystyle
\frac{\sqrt{1+x}}{2},
&x>1.
\end{cases}
\label{eq:collective_luminosity_ratio}
\end{equation}

The upper branch is suppressed as the source
frequency approaches the collective gap,
whereas the lower branch is enhanced.
At the threshold $\omega_0=b$,
\begin{equation}
\frac{P_{\mathrm{dress}}}{P_{\mathrm{GR}}}
=
\frac{1}{\sqrt{2}}.
\end{equation}

In the weak-dressing regime, $x\ll1$,
\begin{equation}
\mathcal R(x)
=
1-\frac{x^2}{8}
-\frac{5x^4}{128}
+O(x^6).
\label{eq:weak_dressing_expansion}
\end{equation}
Hence the leading modification of the
quadrupole formula is
\begin{equation}
P_{\mathrm{dress}}
=
P_{\mathrm{GR}}
\left[
1-\frac{b^2}{32\Omega_o^2}
+
O\left(\frac{b^4}{\Omega_o^4}\right)
\right].
\label{eq:modified_quadrupole_formula}
\end{equation}

Equation~(\ref{eq:modified_quadrupole_formula})
establishes a direct connection between the
Berry curvature induced by the adiabatic
reorganization of the gravitational field
and the quadrupole luminosity of a binary system.
The scale entering this correction is determined
by the quantum geometry of the collective
gravitational sector.

The cancellation of the terms linear in $b$
is a consequence of the symmetric radiative
weights. More generally, unequal weights
would produce a linear contribution
proportional to $(w_--w_+)x/2$.

Although the total luminosity is quadratic
in $b$ at leading order in the symmetric
realization, the individual branches exhibit
an asymmetry already at first order,
\begin{equation}
\frac{P_+-P_-}{P_++P_-}
=
-\frac{b}{2\omega_0}
+
O\left(\frac{b^3}{\omega_0^3}\right).
\label{eq:collective_branch_asymmetry}
\end{equation}

This is an asymmetry between collective
radiative branches. Its interpretation as
a gravitational-wave polarization asymmetry
requires identifying the collective modes
with the physical tensor helicities.

\subsection{Propagation of the collective modes}

The modified dispersion relation also affects
the propagation of gravitational radiation.
This effect is distinct from the modification
of the orbital energy loss derived above.

For a homogeneous effective background,
the outgoing frequency-domain spatial Green
function of a diagonal branch is
\begin{equation}
G_s(\omega,R)
=
\frac{e^{ik_s(\omega)R}}{4\pi c^2R},
\label{eq:collective_spatial_green_function}
\end{equation}
where
\begin{equation}
k_s(\omega)
=
\frac{\omega}{c}
\sqrt{1-s\frac{b}{\omega}}.
\label{eq:collective_propagation_wavenumber}
\end{equation}

For $\omega<b$, the upper branch becomes
evanescent,
\begin{equation}
k_+=i\kappa_+,
\qquad
\kappa_+
=
\frac{\sqrt{\omega(b-\omega)}}{c},
\end{equation}
and its spatial response is exponentially
suppressed,
\begin{equation}
G_+(\omega,R)
\propto
\frac{e^{-\kappa_+R}}{R}.
\end{equation}

In the weak-dressing regime, the wave numbers
admit the expansion
\begin{equation}
k_s(\omega)
=
\frac{\omega}{c}
-s\frac{b}{2c}
-\frac{b^2}{8c\omega}
+
O\left(\frac{b^3}{c\omega^2}\right).
\label{eq:propagation_wavenumber_expansion}
\end{equation}

The relative phase accumulated over a distance
$R$ is therefore
\begin{equation}
\Delta\Phi_{\mathrm{prop}}
=
(k_--k_+)R
=
\frac{bR}{c}
+
O\left(\frac{b^3R}{c\omega^2}\right).
\label{eq:relative_propagation_phase}
\end{equation}

For constant $b$, the leading relative phase
is frequency independent. If the collective
branches correspond to physical helicities,
this contribution may be degenerate with the
polarization orientation of the source.

Equation~(\ref{eq:propagation_wavenumber_expansion})
also contains a common frequency-dependent
propagation phase,
\begin{equation}
\delta\Phi_{\mathrm{common}}
=
-\frac{b^2R}{8c\omega}
+
O\left(\frac{b^4R}{c\omega^3}\right).
\label{eq:common_propagation_phase}
\end{equation}

These propagation effects depend on the
persistence of the collective dispersion
along the radiation trajectory. In the
following analysis, we isolate the generation
phase associated with the modified orbital
energy loss.

\subsection{Inspiral dynamics and gravitational-wave phase}

The modified quadrupole luminosity determines
the rate at which the binary loses orbital
energy. Retaining the leading conservative
Newtonian dynamics, the orbital energy is
\begin{equation}
E_{\mathrm{orb}}
=
-\frac{G_NM\mu}{2r}
=
-\frac{1}{2}\mu(G_NM)^{2/3}
\Omega_o^{2/3}.
\label{eq:binary_orbital_energy}
\end{equation}

The energy balance equation,
\begin{equation}
\frac{dE_{\mathrm{orb}}}{dt}
=
-P_{\mathrm{dress}},
\label{eq:collective_energy_balance}
\end{equation}
gives
\begin{equation}
\dot\Omega_o
=
\frac{3\Omega_o^{1/3}}
{\mu(G_NM)^{2/3}}
P_{\mathrm{dress}}.
\end{equation}

Introducing the chirp mass
\begin{equation}
\mathcal M=\mu^{3/5}M^{2/5},
\end{equation}
and substituting
Eq.~(\ref{eq:dressed_quadrupole_luminosity}),
we obtain
\begin{equation}
\dot\Omega_o
=
\frac{96}{5}
\frac{(G_N\mathcal M)^{5/3}}{c^5}
\Omega_o^{11/3}
\mathcal R\left(\frac{b}{2\Omega_o}\right).
\label{eq:modified_orbital_evolution}
\end{equation}

The gravitational-wave frequency is
\begin{equation}
f=\frac{\omega_0}{2\pi}
=\frac{\Omega_o}{\pi}.
\end{equation}
It is convenient to introduce the magnetic
frequency in hertz,
\begin{equation}
f_B=\frac{b}{2\pi}.
\label{eq:Berry_frequency}
\end{equation}

The frequency evolution then becomes
\begin{equation}
\dot f
=
\dot f_{\mathrm{GR}}
\mathcal R\left(\frac{f_B}{f}\right),
\label{eq:modified_chirp_equation}
\end{equation}
where
\begin{equation}
\dot f_{\mathrm{GR}}
=
\frac{96}{5}\pi^{8/3}
\left(
\frac{G_N\mathcal M}{c^3}
\right)^{5/3}
f^{11/3}.
\label{eq:GR_chirp_equation}
\end{equation}

For $f_B\ll f$, the modified chirp rate is
\begin{equation}
\dot f
=
\dot f_{\mathrm{GR}}
\left[
1-\frac{1}{8}
\left(\frac{f_B}{f}\right)^2
+
O\left(\frac{f_B^4}{f^4}\right)
\right].
\label{eq:weak_dressing_chirp}
\end{equation}

The binary consequently evolves more slowly
through a given frequency interval, modifying
the accumulated gravitational-wave phase.

In the stationary-phase approximation, using
the phase convention adopted here,
\begin{equation}
\frac{d^2\Psi}{df^2}
=
\frac{2\pi}{\dot f}.
\label{eq:stationary_phase_relation}
\end{equation}

Writing
\begin{equation}
\Psi(f)=\Psi_{\mathrm{GR}}(f)
+\delta\Psi_B(f),
\end{equation}
the leading geometric correction satisfies
\begin{equation}
\frac{d^2\delta\Psi_B}{df^2}
=
\frac{2\pi}{\dot f_{\mathrm{GR}}}
\frac{f_B^2}{8f^2}.
\end{equation}

Using Eq.~(\ref{eq:GR_chirp_equation}),
we obtain
\begin{equation}
\frac{d^2\delta\Psi_B}{df^2}
=
\frac{5f_B^2}{384\pi^{5/3}}
\left(
\frac{G_N\mathcal M}{c^3}
\right)^{-5/3}
f^{-17/3}.
\end{equation}

Integrating twice and absorbing the integration
constants into the coalescence time and phase
gives
\begin{equation}
\delta\Psi_B(f)
=
\frac{15}{19712}
\left(
\frac{\pi G_N\mathcal M f}{c^3}
\right)^{-5/3}
\left(\frac{f_B}{f}\right)^2.
\label{eq:Berry_phase_correction}
\end{equation}

The geometric correction scales as $f^{-11/3}$,
whereas the leading Einstein phase scales as
$f^{-5/3}$. The relative correction is therefore
proportional to $f^{-2}$ and corresponds to
a $-3$PN contribution.

Corrections to the gravitational-wave phase have
been extensively investigated within parametrized
post-Einsteinian frameworks
\cite{YunesPretorius,YunesYagiPretorius}.
In the present construction, however, both the
frequency dependence and the coefficient of the
phase correction follow from the collective
gravitational dynamics induced by the Berry
curvature within the adopted radiative model.
The observational parameter therefore has a
specific geometric interpretation in terms of
the adiabatic reorganization of the gravitational
degrees of freedom.

The negative PN order reflects the infrared
character of the collective correction.
Its magnitude increases relative to the
conventional inspiral phase as the frequency
decreases.

The observable frequency $f_B$ determines
the collective magnetic energy,
\begin{equation}
E_B=hf_B=\hbar b=\frac{\hbar^2B}{I},
\label{eq:observable_Berry_energy}
\end{equation}
where the identification with the infrared
energy scale of Sec.~V assumes that $b$ is
approximately constant and representative
of its infrared value.

The radiative calculation assumes adiabatic
validity, the long-wavelength condition
$k_sr\ll1$, a symmetric projected quadrupole
interaction, and an approximately constant
magnetic frequency over the observational
band.

Within this effective description,
Eq.~(\ref{eq:Berry_phase_correction})
provides a direct connection between the
geometry of the dressed gravitational states
and gravitational-wave observations.
%%%%%%%%%%%%%%%%%%%%%%%%%%%%%%%%%%%%%%%%%%%%%%%%%%%%%%%%%%%%%%%%%%%%%%%%%%%%%%%%%%%%%%%%%%%%%%%%%%%%%%%%%%%%%%%%%%%%%%%%%%%%%%%%%%%%%%%%%%%
%%%%%%%%%%%%%%%%%%%%%%%%%%%%%%%%%%%%%%%%%%%%%%%%%%%%%%%%%%%%%%%%%%%%%%%%%%%%%%%%%%%%%%%%%%%%%%%%%%%%%%%%%%%%%%%%%%%%%%%%%%%%%%%%%%%%%%%%%%
%%%%%%%%%%%%%%%%%%%%%%%%%%%%%%%%%%%%%%%%%%%%%%%%%%%%%%%%%%%%%%%%%%%%%%%%%%%%%%%%%%%%%%%%%%%%%%%%%%%%%%%%%%%%%%%%%%%%%%%%%%%%%%%%%%%%%%%%%%%
\section{Gravitational waveforms and observational signatures}

For stationary detector noise characterized by
the one-sided power spectral density $S_n(f)$,
the conventional noise-weighted inner product
is defined by \cite{LindblomOwenBrown}

Using the generation-phase correction
(\ref{eq:Berry_phase_correction}), we construct
the modified waveform
\begin{equation}
\widetilde h_B(f)
=
\widetilde h_{\mathrm{GR}}(f)
e^{-i\delta\Psi_B(f)},
\label{eq:Berry_waveform}
\end{equation}
where the sign of the exponential follows the
Fourier convention used in the numerical analysis
of Sec.~IX.

We retain the conventional inspiral amplitude
and use the detector-frame chirp mass.
The analysis isolates the generation-phase
correction, without including additional
amplitude or propagation effects.

\subsection{Mismatch and idealized sensitivity}

For stationary detector noise characterized by
the one-sided power spectral density $S_n(f)$,
the noise-weighted inner product is defined by
\begin{equation}
(a|b)
=
4\,\mathrm{Re}
\int_{f_l}^{f_h}df\,
\frac{\widetilde a^*(f)\widetilde b(f)}
{S_n(f)}.
\label{eq:noise_weighted_inner_product}
\end{equation}

At fixed intrinsic binary parameters, the
mismatch between the conventional and modified
waveforms is
\begin{equation}
\mathscr M(f_B)
=
1-
\max_{\Delta t,\Delta\phi}
\frac{(h_{\mathrm{GR}}|h_B)}
{\sqrt{(h_{\mathrm{GR}}|h_{\mathrm{GR}})
(h_B|h_B)}}.
\label{eq:waveform_mismatch}
\end{equation}

For the restricted inspiral amplitude,
$|\widetilde h(f)|\propto f^{-7/6}$,
maximization over the coalescence phase gives
\begin{equation}
\mathscr M(f_B)
=
1-\max_{\Delta t}
\frac{
\left|
\displaystyle\int_{f_l}^{f_h}
df\,w(f)
e^{-i[\delta\Psi_B(f)+2\pi f\Delta t]}
\right|
}{
\displaystyle\int_{f_l}^{f_h}df\,w(f)
},
\label{eq:Berry_mismatch}
\end{equation}
where
\begin{equation}
w(f)=\frac{f^{-7/3}}{S_n(f)}.
\end{equation}

For an illustrative binary with parameters
representative of GW170817, we take
\begin{equation}
\mathcal M=1.188M_\odot,
\qquad
\rho=32.4,
\end{equation}
and the frequency interval
\begin{equation}
f_l=23\,\mathrm{Hz},
\qquad
f_h=1000\,\mathrm{Hz}.
\end{equation}

To estimate the idealized sensitivity, we use
an analytic approximation to the Advanced LIGO
design noise \cite{LunaSintes},
\begin{equation}
S_n(f)
=
10^{-49}
\left[
x^{-4.14}-5x^{-2}
+
111\frac{1-x^2+x^4/2}{1+x^2/2}
\right]
\,\mathrm{Hz}^{-1},
\label{eq:analytic_LIGO_PSD}
\end{equation}
with
\begin{equation}
x=\frac{f}{215\,\mathrm{Hz}}.
\end{equation}

The mismatch is evaluated by trapezoidal
integration with a frequency spacing of
$0.05\,\mathrm{Hz}$ and numerical refinement
of the maximum over the time interval
$\Delta t\in[-0.04,0.04]\,\mathrm{s}$.
The results are presented in
Table~\ref{tab:Berry_mismatch}.

\begin{table}[htbp]
\centering
\caption{Illustrative fixed-parameter mismatch
and Berry-induced generation-phase correction
for a GW170817-like binary.}
\label{tab:Berry_mismatch}
\begin{tabular}{ccc}
\hline\hline
$f_B$ (Hz) &
$\mathscr M$ &
$\delta\Psi_B(23\,\mathrm{Hz})$ (rad) \\
\hline
0.10 & $1.0576\times10^{-7}$ & 0.00604 \\
0.25 & $4.1312\times10^{-6}$ & 0.03775 \\
0.50 & $6.6060\times10^{-5}$ & 0.15099 \\
1.00 & $1.0470\times10^{-3}$ & 0.60395 \\
2.00 & $1.4418\times10^{-2}$ & 2.41579 \\
3.00 & $4.1031\times10^{-2}$ & 5.43552 \\
4.00 & $6.3963\times10^{-2}$ & 9.66315 \\
5.00 & $8.9507\times10^{-2}$ & 15.09867 \\
\hline\hline
\end{tabular}
\end{table}

For small phase corrections, the mismatch
can be expressed as
\begin{equation}
\mathscr M
=
\frac{1}{2}
\min_{a,d}
\left\langle
(\delta\Psi_B-a-df)^2
\right\rangle_w
+
O(f_B^8),
\label{eq:perturbative_Berry_mismatch}
\end{equation}
where the weighted average is defined by
\begin{equation}
\langle X\rangle_w
=
\frac{
\displaystyle\int_{f_l}^{f_h}df\,w(f)X(f)
}{
\displaystyle\int_{f_l}^{f_h}df\,w(f)
}.
\end{equation}

The parameters $a$ and $d$ account for the
degeneracy with the coalescence phase and time,
respectively. Since $\delta\Psi_B\propto f_B^2$,
the leading mismatch satisfies
\begin{equation}
\mathscr M\propto f_B^4.
\label{eq:Berry_mismatch_scaling}
\end{equation}

Following the conventional waveform
distinguishability criterion
\cite{LindblomOwenBrown},
\begin{equation}
2\rho^2\mathscr M_{\mathrm{crit}}=1.
\end{equation}
For $\rho=32.4$, this gives
\begin{equation}
\mathscr M_{\mathrm{crit}}
=
4.763\times10^{-4}.
\end{equation}

The corresponding magnetic frequency and
energy scales are
\begin{equation}
f_{B,\mathrm{sens}}
=
0.820\,\mathrm{Hz},
\end{equation}
\begin{equation}
b_{\mathrm{sens}}
=
5.153\,\mathrm{s}^{-1},
\end{equation}
and
\begin{equation}
E_{B,\mathrm{sens}}
=
3.392\times10^{-15}\,\mathrm{eV}.
\label{eq:idealized_Berry_sensitivity}
\end{equation}

This result provides an estimate of the
sensitivity to the collective magnetic energy
at fixed intrinsic binary parameters.
Correlations with masses, spins, and tidal
deformabilities can reduce the mismatch and
must therefore be incorporated when extracting
observational constraints.

We address these correlations in the following
section through a Bayesian analysis of GW170817
using the measured strain and event-specific
noise power spectral densities.
%%%%%%%%%%%%%%%%%%%%%%%%%%%%%%%%%%%%%%%%%%%%%%%%%%%%%%%%%%%%%%%%%%%%%%%%%%%%%%%%%%%%%%%%%%%%%%%%%%%%%%%%%%%%%%%%%%%%%%%%%%%%%%%%%%%%%%%%%%%%%%%%%%%%%%%%o
%%%%%%%%%%%%%%%%%%%%%%%%%%%%%%%%%%%%%%%%%%%%%%%%%%%%%%%%%%%%%%%%%%%%%%%%%%%%%%%%%%%%%%%%%%%%%%%%%%%%%%%%%%%%%%%%%%%%%%%%%%%%%%%%%%%%%%%%%%%%%%%%%%%%%%%%%
%%%%%%%%%%%%%%%%%%%%%%%%%%%%%%%%%%%%%%%%%%%%%%%%%%%%%%%%%%%%%%%%%%%%%%%%%%%%%%%%%%%%%%%%%%%%%%%%%%%%%%%%%%%%%%%%%%%%%%%%%%%%%%%%%%%%%%%%%%%%%%%%%%%%%%%%o
%%%%%%%%%%%%%%%%%%%%%%%%%%%%%%%%%%%%%%%%%%%%%%%%%%%%%%%%%%%%%%%%%%%%%%%%%%%%%%%%%%%%%%%%%%%%%%%%%%%%%%%%%%%%%%%%%%%%%%%%%%%%%%%%%%%%%%%%%%%%%%%%%%%%%%%%%
\section{Numerical analysis and observational constraints from GW170817}
\label{sec:gw170817}

We use gravitational-wave observations of GW170817
to constrain the collective magnetic frequency
introduced in Sec.~V through the generation-phase
correction derived in Sec.~VII. The analysis
examines the dependence of the inferred energy
scale on the waveform approximant and prior
measure, together with its correlations with
the conventional binary parameters.
\subsection{Strain data and noise characterization}

We analyze a 128 s segment of the cleaned H1,
L1 and V1 strain publicly available through the
Gravitational Wave Open Science Center
\cite{GWOSC}, starting at GPS time 1187008766.
The original data, sampled at 16384 Hz, are
detrended and resampled to 4096 Hz using
polyphase filtering with two seconds of padding
on either side. A Tukey window with parameter
0.02 is applied before Fourier transformation.

\begin{figure}[!htbp]
\centering
\includegraphics[width=0.95\linewidth]{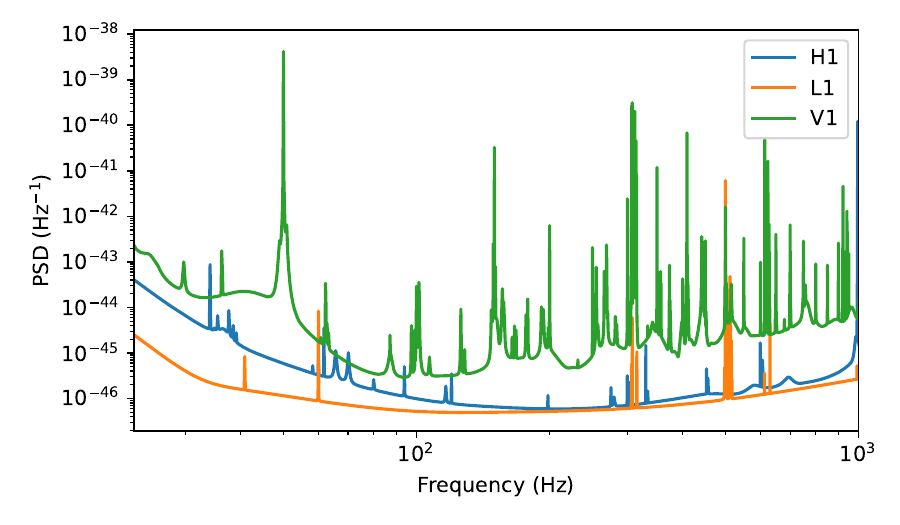}
\caption{Event-specific noise power spectral
densities used in the GW170817 analysis.}
\label{fig:berry_psd}
\end{figure}

We use the event-specific one-sided noise power
spectral densities shown in Fig.~\ref{fig:berry_psd},
interpolated onto the Fourier grid. The analysis
covers the frequency interval 23--1000 Hz, with
frequency spacing $1/128$ Hz.

For detector $I$, the noise-weighted inner
product introduced in Sec.~VIII becomes
\begin{equation}
(a|b)_I
=
4\operatorname{Re}
\int_{23\,\mathrm{Hz}}^{1000\,\mathrm{Hz}}
\frac{\tilde a^*(f)\tilde b(f)}{S_I(f)}\,df.
\label{eq:detector_inner_product}
\end{equation}

\begin{figure}[!htbp]
\centering
\includegraphics[width=0.95\linewidth]{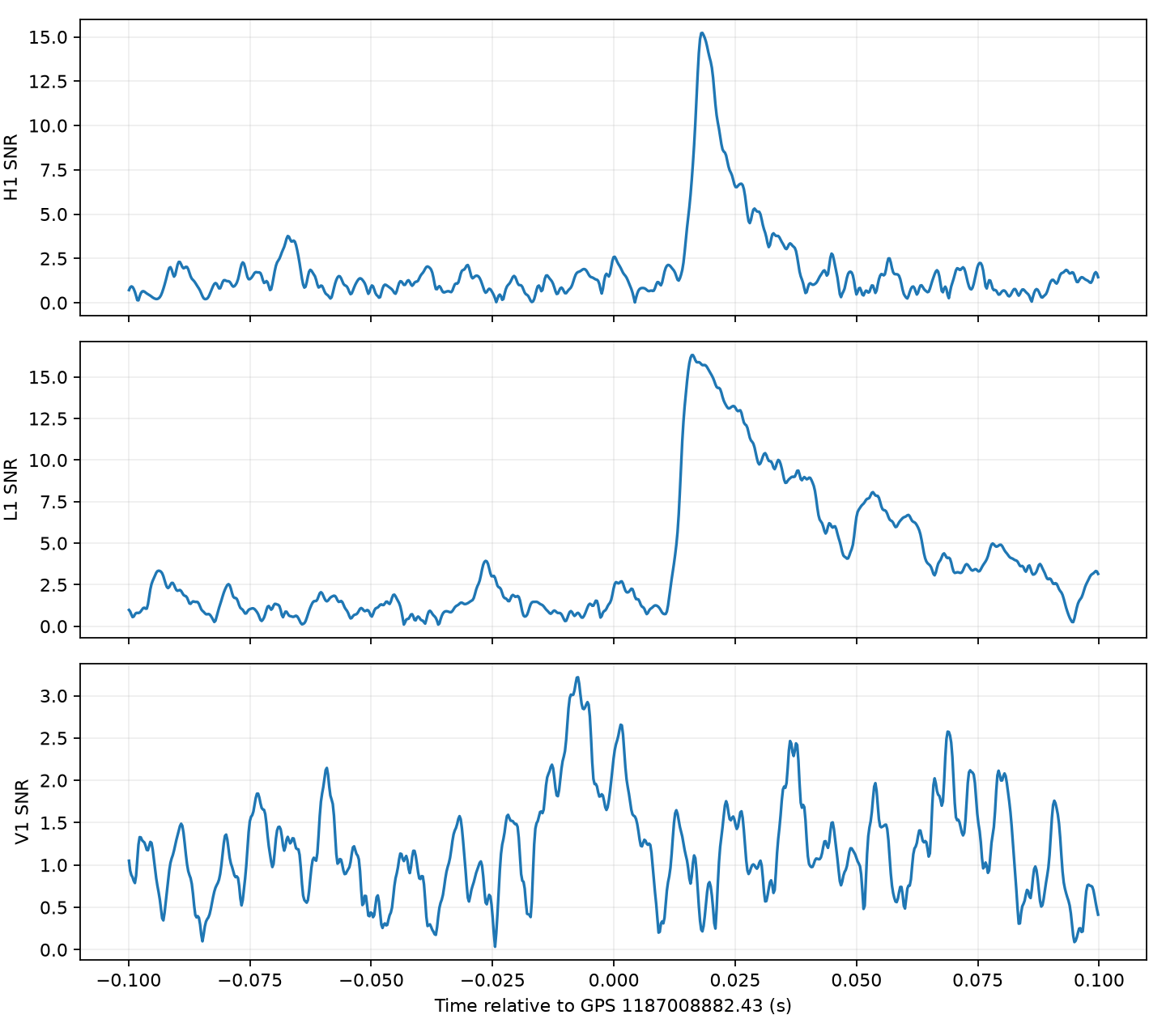}
\caption{Individual matched-filter signal-to-noise
ratios for GW170817 obtained using a
general-relativistic waveform. From top to bottom:
Hanford (H1), Livingston (L1), and Virgo (V1).
Time is measured relative to GPS 1187008882.43.
These detector-specific responses provide a
preliminary characterization of the signal
prior to the coherent Bayesian analysis.}
\label{fig:strain_GR}
\end{figure}

Figure~\ref{fig:strain_GR} shows the individual
detector matched-filter signal-to-noise ratios
obtained using a general-relativistic template.

The differences between the detector-dependent
signal-to-noise ratios reflect their instrumental
sensitivities and antenna responses to GW170817.
While these individual responses characterize
the observed signal, the coherent network
likelihood combines the information from all
three detectors to constrain the collective
geometric contribution to the gravitational
waveform.

\subsection{Waveform implementation and likelihood}

The waveform (\ref{eq:Berry_waveform}) is implemented using TaylorF2
and IMRPhenomD\_NRTidalv2 \cite{Dietrich},
with aligned spins and individual tidal
deformabilities.
Both approximants incorporate the generation-phase
correction (\ref{eq:Berry_phase_correction})
using the numerical Fourier convention
specified in Sec.~VIII.

The sky position is fixed at right ascension
$197.4504^\circ$ and declination
$-23.3815^\circ$. Detector antenna responses
and geocentric time delays are evaluated at
GPS time 1187008882.43.

Assuming independent stationary Gaussian noise
in the three detectors, the coherent log
likelihood is
\begin{equation}
\ln\mathcal L
=
-\frac{1}{2}
\sum_I(d_I-h_I|d_I-h_I)_I
+\mathrm{const}.
\label{eq:coherent_likelihood}
\end{equation}

For a unit-distance template, let $R(t)$ denote
the modulus of the coherent complex matched-filter
numerator and
\begin{equation}
A=\sum_I(h_I|h_I)_I
\end{equation}
its squared network norm.

Marginalization over a uniform coalescence
phase gives, up to a parameter-independent
normalization,
\begin{equation}
\mathcal L_\phi(t,D)
=
I_0\left(\frac{R(t)}{D}\right)
\exp\left(-\frac{A}{2D^2}\right),
\label{eq:phase_marginalized_likelihood}
\end{equation}
where $D$ is the luminosity distance expressed
numerically in Mpc and $I_0$ is the modified
Bessel function of the first kind.

The likelihood is averaged over a uniform
time grid extending approximately $0.04$ s
on either side of the reference GPS time.
Distance marginalization is performed using
48-point Gauss--Legendre quadrature with a
truncated Gaussian prior of mean 40.7 Mpc,
standard deviation 2.4 Mpc, and support
30--55 Mpc.

The fixed-parameter mismatch calculated in
Sec.~VIII does not account for correlations
between the geometric correction and the
intrinsic binary parameters.

\begin{figure}[!htbp]
\centering
\includegraphics[width=0.95\linewidth]{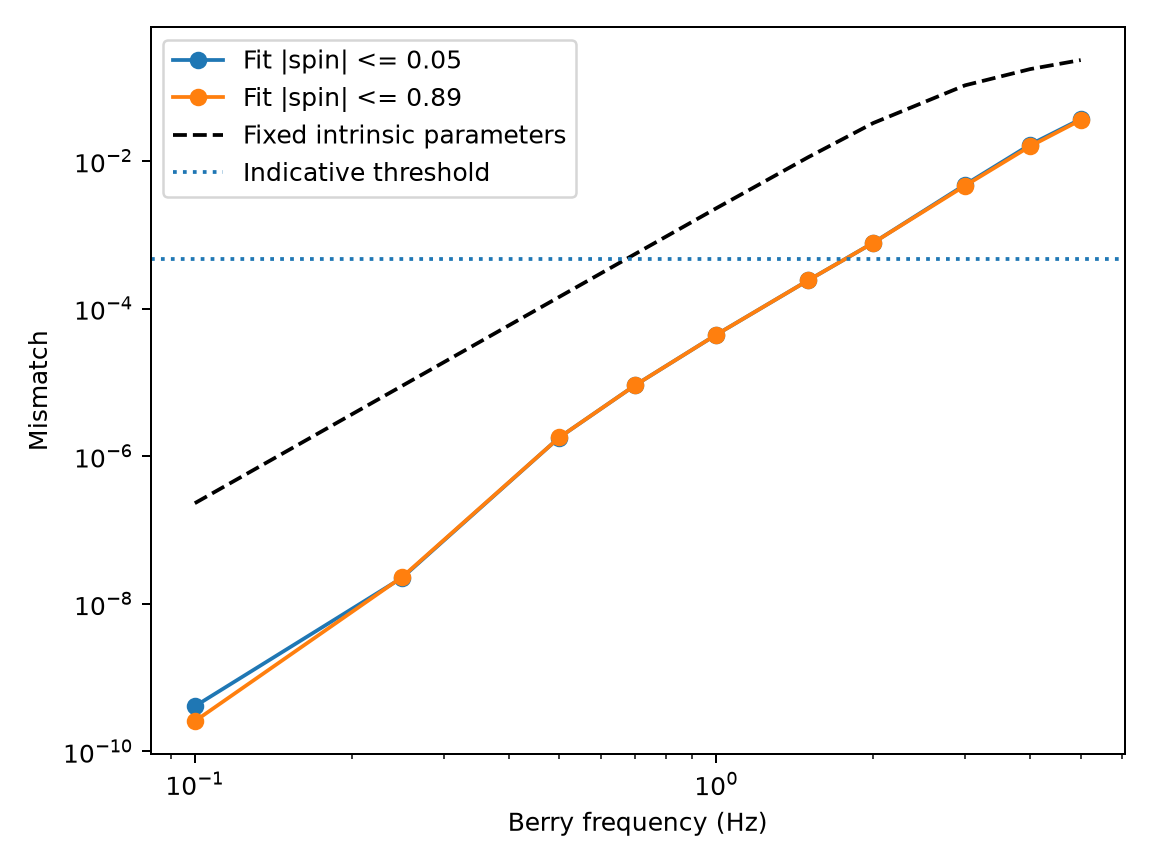}
\caption{Mismatch as a function of the Berry
frequency for fixed intrinsic parameters
(black dashed line) and after parameter
optimization with spin bounds $|\chi_i|\leq 0.05$
(blue) and $|\chi_i|\leq 0.89$ (orange).
The horizontal dotted line indicates the
idealized sensitivity threshold introduced
in Sec.~VIII. Both axes are logarithmic.}
\label{fig:berry_optimization}
\end{figure}

Figure~\ref{fig:berry_optimization} compares
the mismatch obtained with fixed intrinsic
parameters with that resulting from numerical
optimization of the binary parameters under
two different spin bounds.

The substantial reduction of the mismatch
after optimization demonstrates that part
of the Berry-induced phase correction can
be compensated by variations of the
conventional binary parameters.

The nearly coincident optimized curves
indicate that extending the allowed spin
range has little influence on the resulting
mismatch within the parameter space explored.

The fixed-parameter sensitivity therefore
overestimates the ability to resolve the
geometric correction. This motivates the
joint Bayesian inference of the magnetic
frequency and the binary parameters.

\subsection{Bayesian inference and model comparison}

The sampled binary parameters have independent
uniform priors over the following intervals:
\begin{equation}
\mathcal M/M_\odot\in[1.185,1.21],
\qquad
q\in[0.65,1],
\end{equation}
\begin{equation}
\chi_i\in[-0.05,0.05],
\qquad
\Lambda_i\in[0,2000],
\end{equation}
and
\begin{equation}
\cos\iota\in[-1,1],
\qquad
\psi\in[0,\pi],
\end{equation}
where $\mathcal M$ is the detector-frame chirp
mass, $q=m_2/m_1$ is the mass ratio, $\chi_i$
are the aligned dimensionless spins, $\Lambda_i$
are the individual tidal deformabilities,
$\iota$ is the inclination angle, and $\psi$
is the polarization angle.

The reference hypothesis $H_{\mathrm{GR}}$
corresponds to $f_B=0$, whereas the geometric
hypothesis $H_B$ allows
\begin{equation}
0\leq f_B\leq F,
\qquad F=5\,\mathrm{Hz}.
\end{equation}

We consider two normalized prior measures,
\begin{equation}
\pi_1(f_B)=\frac{1}{F},
\qquad
\pi_2(f_B)=\frac{2f_B}{F^2},
\label{eq:Berry_frequency_priors}
\end{equation}
corresponding to uniform distributions in
$f_B$ and $f_B^2$, respectively. The second
choice is motivated by the quadratic
dependence of the generation-phase correction
on the magnetic frequency.

For a hypothesis $H$, the posterior
distribution is
\begin{equation}
p(\boldsymbol\theta|d,H)
=
\frac{
\mathcal L(d|\boldsymbol\theta,H)
\pi(\boldsymbol\theta|H)
}{Z_H},
\end{equation}
where the evidence is
\begin{equation}
Z_H
=
\int d\boldsymbol\theta\,
\mathcal L(d|\boldsymbol\theta,H)
\pi(\boldsymbol\theta|H).
\end{equation}

The Bayes factor comparing the geometric
and reference hypotheses is
\begin{equation}
\mathcal B_{B/\mathrm{GR}}
=
\frac{Z_B}{Z_{\mathrm{GR}}}.
\label{eq:Berry_Bayes_factor}
\end{equation}

The 90\% upper credible limit on the
magnetic frequency is determined from
the marginalized posterior,
\begin{equation}
\int_0^{f_{B,90}}
p(f_B|d,H_B)\,df_B=0.90.
\label{eq:Berry_credible_limit}
\end{equation}

We employ static nested sampling \cite{Skilling}
as implemented in the \texttt{dynesty} package
\cite{Speagle}, with 1000 live points, multi-ellipsoidal bounds,
random-walk sampling, and a stopping
tolerance $\Delta\ln Z=0.05$.
The random seeds are 314159 for the reference
hypothesis and 314160 for the geometric
hypothesis.

The results for the prior uniform in $f_B^2$
are obtained by importance reweighting
the uniform-frequency posterior by
$2f_B/F$, including the corresponding
correction to the evidence.

The inferred frequency and energy limits,
Bayes factors, and effective posterior
sample sizes are summarized in
Table~\ref{tab:Berry_constraints}.

\begin{table*}[t]
\caption{GW170817 constraints obtained from
the 1000-live-point runs. Energy limits
are expressed in units of $10^{-15}$ eV.}
\label{tab:Berry_constraints}
\begin{ruledtabular}
\begin{tabular}{lrrrr}
&
\multicolumn{2}{c}{TaylorF2}
&
\multicolumn{2}{c}{IMRPhenomD\_NRTidalv2}
\\
Quantity
& uniform $f_B$
& uniform $f_B^2$
& uniform $f_B$
& uniform $f_B^2$
\\
$f_{B,90}$ (Hz)
&2.001&2.269&1.940&2.185\\
$E_{B,90}$
&8.275&9.385&8.025&9.035\\
$\ln\mathcal B_{B/\mathrm{GR}}$
&-0.866&-1.662&-0.892&-1.739\\
$\mathcal B_{B/\mathrm{GR}}$
&0.421&0.190&0.410&0.176\\
Effective posterior sample size
&6059&4376&5896&4276\\
\end{tabular}
\end{ruledtabular}
\end{table*}

\begin{figure}[!htbp]
\centering
\includegraphics[width=0.95\linewidth]{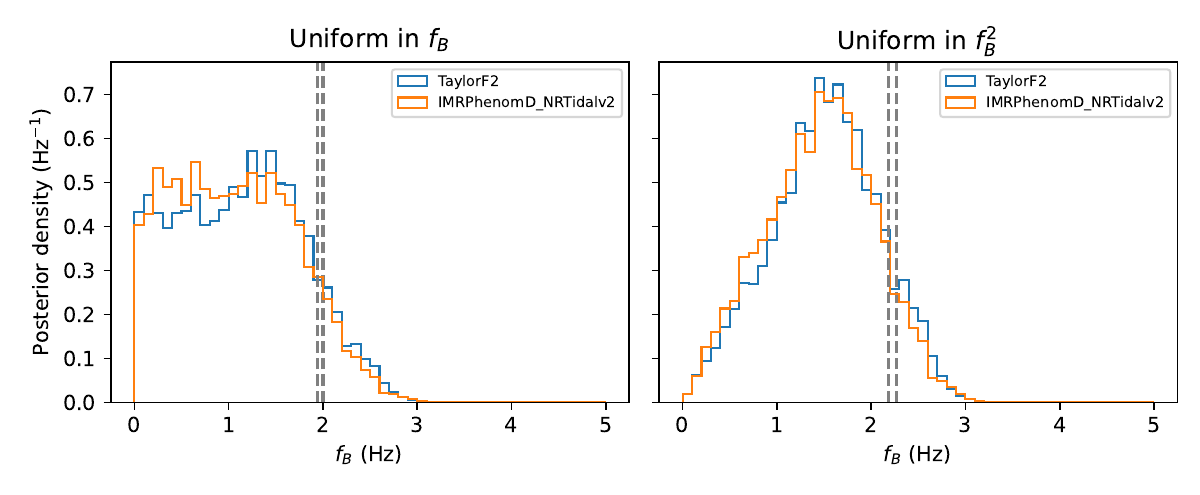}
\caption{Marginalized posterior probability
densities of the Berry frequency $f_B$.
The left panel corresponds to a uniform
prior in $f_B$, and the right panel to a
uniform prior in $f_B^2$.
The blue and orange histograms correspond
to TaylorF2 and IMRPhenomD\_NRTidalv2,
respectively. The vertical dashed lines
indicate the corresponding 90\% upper
credible limits.}
\label{fig:berry_posterior}
\end{figure}

The marginalized posterior distributions
are shown in Fig.~\ref{fig:berry_posterior}.
The inferred upper limits exhibit a
relatively weak dependence on the waveform
approximant and remain within the same
energy range for both prior measures.

\subsection{Numerical stability and waveform dependence}

The stability of the inferred magnetic
frequency is examined by increasing the
number of live points and comparing
different waveform approximants.

For the uniform-frequency prior, the
500-live-point TaylorF2 calculation gives
\begin{equation}
f_{B,90}=2.082\,\mathrm{Hz},
\end{equation}
and
\begin{equation}
\ln\mathcal B_{B/\mathrm{GR}}
=
-0.785\pm0.261.
\end{equation}

Increasing the number of live points to
1000 gives
\begin{equation}
f_{B,90}=2.001\,\mathrm{Hz},
\end{equation}
and
\begin{equation}
\ln\mathcal B_{B/\mathrm{GR}}
=
-0.866\pm0.171.
\end{equation}

The corresponding IMRPhenomD\_NRTidalv2
calculation yields
\begin{equation}
f_{B,90}=1.940\,\mathrm{Hz},
\end{equation}
and
\begin{equation}
\ln\mathcal B_{B/\mathrm{GR}}
=
-0.892\pm0.174.
\end{equation}

Increasing the number of live points
changes the TaylorF2 frequency limit
by approximately 3.9\%, while changing
the waveform approximant produces
differences of 3.03\% and 3.72\% for
the uniform and quadratic frequency
priors, respectively.

These comparisons support the numerical
stability of the inferred energy scale
under the variations considered.

The Bayes factors do not provide statistical
evidence for a nonzero magnetic frequency.
The observational result is therefore an
upper constraint on the magnitude of the
collective geometric correction.

The quoted evidence uncertainties correspond
to nested-sampling errors. A complete
systematic-error assessment requires further
convergence tests and an examination of
calibration, data conditioning, and
waveform-model uncertainties.

\subsection{Posterior correlations}

The joint posterior distributions provide
information about the interplay between
the collective geometric correction and
the conventional binary dynamics.

We calculate weighted Pearson correlation
coefficients using the nested-sampling
posterior weights.

In addition to the chirp mass and mass ratio,
we consider the effective aligned spin
\begin{equation}
\chi_{\mathrm{eff}}
=
\frac{\chi_1+q\chi_2}{1+q},
\end{equation}
and the effective tidal deformability
\begin{equation}
\tilde\Lambda
=
\frac{16}{13}
\frac{
(1+12q)\Lambda_1
+
(q+12)q^4\Lambda_2
}{
(1+q)^5
}.
\end{equation}

The correlation coefficients obtained
under the uniform-frequency prior are
reported in Table~\ref{tab:Berry_correlations}.

\begin{table}[t]
\caption{Weighted Pearson correlations
between the magnetic frequency $f_B$
and the binary parameters under the
uniform-frequency prior.}
\label{tab:Berry_correlations}
\begin{ruledtabular}
\begin{tabular}{lrr}
Parameter&TaylorF2&NRTidalv2\\
$\mathcal M$&0.829&0.833\\
$q$&0.117&0.054\\
$\chi_{\mathrm{eff}}$&0.372&0.425\\
$\tilde\Lambda$&0.357&0.344\\
\end{tabular}
\end{ruledtabular}
\end{table}

\begin{figure*}[!htbp]
\centering
\includegraphics[width=0.95\linewidth]{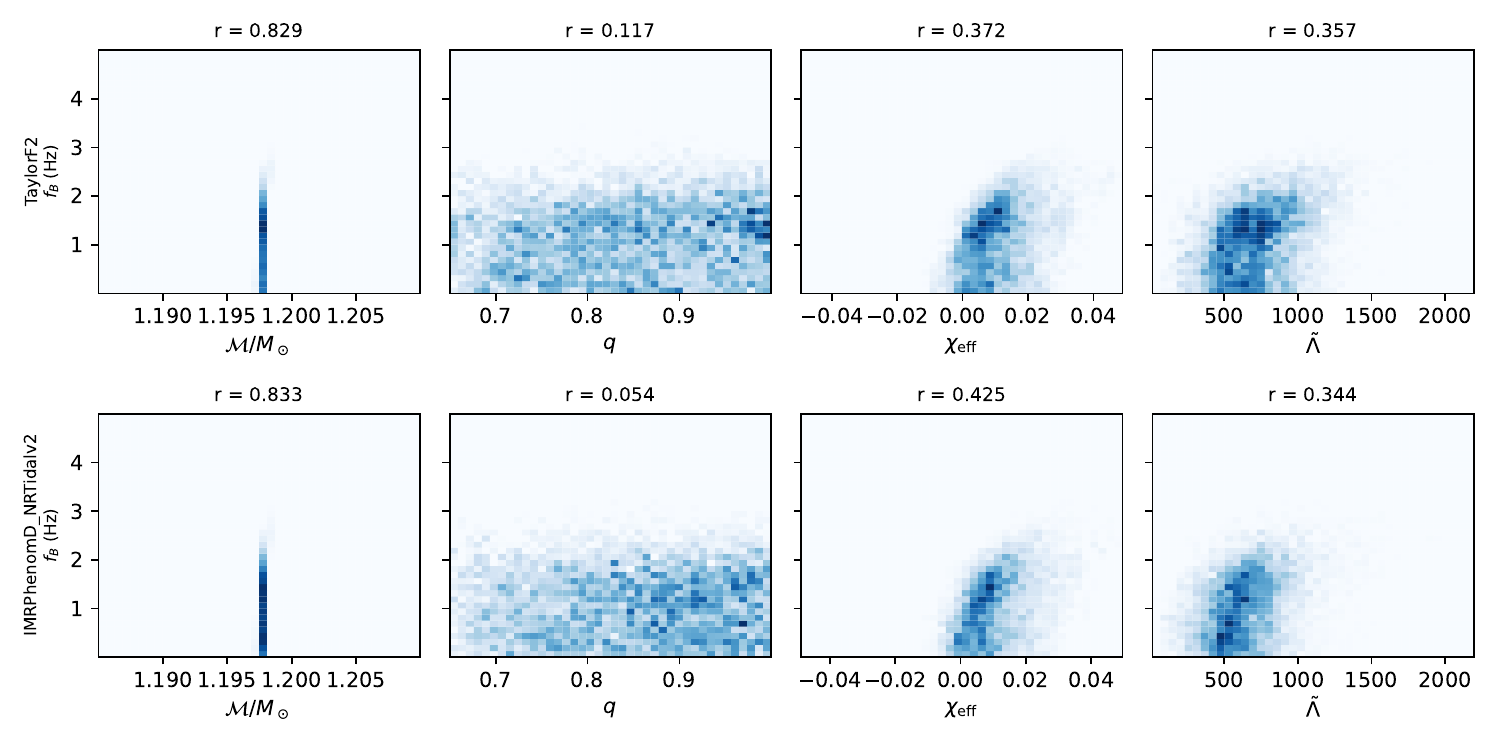}
\caption{Weighted two-dimensional marginalized
posterior distributions of the Berry frequency
$f_B$ and the conventional binary parameters:
detector-frame chirp mass $\mathcal M$, mass
ratio $q$, effective aligned spin
$\chi_{\mathrm{eff}}$, and effective tidal
deformability $\tilde\Lambda$.
The upper and lower rows correspond to
TaylorF2 and IMRPhenomD\_NRTidalv2,
respectively, under the uniform-frequency
prior. Each panel displays the weighted
Pearson correlation coefficient $r$.
The distributions characterize the statistical
degeneracies between the collective geometric
correction and the conventional binary
parameters.}
\label{fig:berry_correlations}
\end{figure*}

The strongest correlation occurs between the
magnetic frequency and the detector-frame chirp
mass, with correlation coefficients of approximately
$0.83$ for both waveform approximants. This behavior
can be understood from the structure of the inspiral
phase, in which an increase in the chirp mass reduces
the leading general-relativistic contribution,
partially compensating the positive geometric
correction. Since these contributions exhibit
different frequency dependences, $f^{-5/3}$ and
$f^{-11/3}$, respectively, this compensation remains
partial and does not lead to an exact degeneracy.

The correlations with the effective spin and tidal
deformability are moderate, while that with the
mass ratio is comparatively weak. The fact that
both waveform approximants exhibit a similar
correlation structure suggests that the dominant
parameter degeneracy is primarily determined by
the frequency dependence of the inspiral phase,
rather than by the particular waveform model.
Consequently, a reliable constraint on the
collective magnetic energy requires its joint
inference with the intrinsic parameters of the
binary, particularly the chirp mass.

\subsection{Geometric interpretation}

The observational limits summarized in
Table~\ref{tab:Berry_constraints} provide
quantitative information about the collective
gravitational spectrum derived in Sec.~V.

For the prior uniform in $f_B$, the
90\% upper credible limits on the magnetic
energy lie in the interval
\begin{equation}
E_{B,90}
\simeq
(8.0\text{--}8.3)\times10^{-15}\,\mathrm{eV}.
\end{equation}

For the prior uniform in $f_B^2$, the
corresponding interval is
\begin{equation}
E_{B,90}
\simeq
(9.0\text{--}9.4)\times10^{-15}\,\mathrm{eV}.
\end{equation}

The four analyses therefore constrain
the characteristic collective energy
to the order of magnitude
\begin{equation}
E_B\lesssim 10^{-14}\,\mathrm{eV}
\label{eq:observational_Berry_bound}
\end{equation}
at 90\% posterior credibility within
the adopted radiative model.

Using Eq.~(\ref{eq:observable_Berry_energy}),
this result constrains the ratio between
the induced Berry curvature and the
effective gravitational inertia,
\begin{equation}
\frac{|B|}{I}
\lesssim
\frac{10^{-14}\,\mathrm{eV}}{\hbar^2}.
\label{eq:observational_curvature_bound}
\end{equation}

The bound thus has a direct geometric
interpretation in terms of the magnetic
algebra induced by the Born--Oppenheimer
projection.

For the isotropic diagonal realization,
it also constrains the separation between
the two collective excitation branches,
\begin{equation}
\hbar(\omega_+-\omega_-)
\lesssim 10^{-14}\,\mathrm{eV}.
\label{eq:observational_branch_bound}
\end{equation}

The physical quantity constrained here
is the effective collective energy in
the observational frequency band.
Its identification with the deep-infrared
limit requires the scale dependence
discussed in Sec.~VI.

Consequently, gravitational-wave observations
provide quantitative information that
can be incorporated as infrared boundary
data in the Hamiltonian formulation of
the renormalization group.

The present constraint is conditional on
the adopted generation-phase model and
prior measures. Its further refinement
requires independent sampling runs,
documentation of the original strain-release
identifiers, an injection test of the
numerical Fourier convention, and an
assessment of calibration and data-conditioning
uncertainties.

%%%%%%%%%%%%%%%%%%%%%%%%%%%%%%%%%%%%%%%%%%%%%%%%%%%%%%%%%%%%%%%%%%%%%%%%%%%%%%%%%%%%%%%%%%%%%%%%%%%%%%%%%%%%%%%%%%%%%%%%%%%%%%%%%%%%%%%%%%%
%%%%%%%%%%%%%%%%%%%%%%%%%%%%%%%%%%%%%%%%%%%%%%%%%%%%%%%%%%%%%%%%%%%%%%%%%%%%%%%%%%%%%%%%%%%%%%%%%%%%%%%%%%%%%%%%%%%%%%%%%%%%%%%%%%%%%%%%%%
%%%%%%%%%%%%%%%%%%%%%%%%%%%%%%%%%%%%%%%%%%%%%%%%%%%%%%%%%%%%%%%%%%%%%%%%%%%%%%%%%%%%%%%%%%%%%%%%%%%%%%%%%%%%%%%%%%%%%%%%%%%%%%%%%%%%%%%%%%%
\section{Discussion and conclusions}

The central purpose of this work has been to
investigate the infrared structure of quantum gravity
starting from the Hamiltonian formulation of Einstein
gravity and the quantum geometry induced by the
adiabatic separation of its physical degrees of
freedom.

An essential ingredient of this construction is the
role of the asymptotic observer. In an asymptotically
flat spacetime, the observer can be operationally
distinguished from the gravitational system being
quantized. The asymptotic structure provides a
physical notion of time, while the Regge--Teitelboim
charge, defined on the reduced physical phase space,
generates quantum evolution.

This formulation allows us to retain the conventional
structure of quantum mechanics, including unitary
evolution and the interpretation of physical
observables, without introducing an external time
coordinate in the bulk.

The Born--Oppenheimer separation introduces a second
essential ingredient. The dependence of the fast
gravitational states on the slow metric induces a
Berry connection in the gravitational configuration
space. As a consequence, the projected gravitational
momenta satisfy the magnetic algebra
\begin{equation}
[\Pi_A,\Pi_B]
=
i\hbar^2\mathcal F_{AB}.
\end{equation}

The emergence of this algebra is a quantum effect
associated with the geometry of the gravitational
states. Its origin is independent of the
post-Newtonian expansion, whose role is to organize
the dynamical contributions to the asymptotic
Hamiltonian and, in particular, to incorporate
the radiative degrees of freedom.

The explicit calculation of the induced curvature
illustrates the importance of the spectral structure
of the fast gravitational sector. Whereas the real
nondegenerate vacuum has vanishing local Berry
curvature, an excited gravitational multiplet can
support a nonvanishing matrix-valued curvature.
The quantum geometry of the gravitational field
therefore depends on the sector of the Hilbert space
under consideration.

The magnetic algebra establishes a mathematical
connection with continuous topological insulators
and generalized Landau problems. This correspondence
is particularly useful because it allows us to
investigate the spectral and potentially topological
properties of quantum gravity using geometric and
algebraic methods developed in other areas of quantum
physics.

An important physical consequence of the induced
geometry is the collective character of the
gravitational excitations. The dependence of the
fast gravitational states on the slow configuration
implies a reorganization of the reference Fock
states. The resulting dressed states can be
interpreted in terms of graviton clouds, whose
collective dynamics differs from that of the
elementary excitations of the reference perturbative
representation.

The collective Hamiltonian exhibits two excitation
branches,
\begin{equation}
\omega_\pm(k)
=
\sqrt{c^2k^2+\frac{b^2}{4}}
\pm\frac{b}{2}.
\end{equation}

For a finite nonzero magnetic frequency, the two
branches exhibit qualitatively different behavior
in the deep infrared. One branch develops an energy
gap, while the other remains gapless and exhibits
a quadratic dispersion relation.

This result reveals the emergence of a characteristic
infrared energy scale,
\begin{equation}
E_B
=
\hbar b
=
\frac{\hbar^2|B|}{I}.
\end{equation}

Unlike the Planck scale, which is constructed from
the fundamental constants of the theory, this scale
originates from the collective quantum dynamics of
the gravitational field. It is determined by the
interplay between the induced Berry curvature and
the effective gravitational inertia.

The emergence of such a scale suggests that the
physical manifestations of quantum gravity need
not be restricted to extremely high energies.
The collective organization of the gravitational
degrees of freedom can also produce distinctive
phenomena in the opposite limit, namely, the deep
infrared regime.

The renormalization-group formulation provides a
natural framework for investigating the stability
and scale dependence of these collective properties.
In particular, the two dispersion functions satisfy
the relation
\begin{equation}
F_+F_-=Z,
\end{equation}
which implies that their anomalous exponents become
opposite when the kinetic sector reaches a fixed
point.

Furthermore, a stationary nonvanishing magnetic
energy scale requires
\begin{equation}
\frac{\beta_B}{B}
=
\frac{\beta_I}{I}.
\end{equation}

The persistence of a finite infrared scale is
therefore governed by the relative renormalization
of the two geometric structures rather than by
their individual scale dependence.

The Hamiltonian formulation of the renormalization
group also provides a means of incorporating
physical infrared observables as boundary data.
This observation is particularly relevant to the
present construction, since gravitational-wave
observations can supply quantitative information
about the characteristic collective energy scale.

To investigate the observational consequences of
the induced quantum geometry, we have considered
gravitational radiation from a binary system.
Within the effective quadrupole coupling adopted
here, the existence of two collective branches
modifies the phase space available for gravitational
radiation and consequently the luminosity of the
binary.

The resulting correction to the inspiral phase
exhibits the characteristic frequency dependence
\begin{equation}
\delta\Psi_B(f)\propto f^{-11/3},
\end{equation}
corresponding to a relative $-3$PN contribution.
The increasing relevance of this correction at
low frequencies reflects the infrared character
of the underlying geometric mechanism.

A particularly important result of the present
investigation is that the characteristic energy
scale can be constrained using gravitational-wave
observations.

Our Bayesian analysis of GW170817 yields the
upper credible limit
\begin{equation}
E_B\lesssim 10^{-14}\,{\rm eV},
\end{equation}
at the $90\%$ credibility level within the adopted
radiative model.

More precisely, the upper limits obtained using
the two waveform approximants and the two prior
measures lie approximately between
$8.0\times10^{-15}\,{\rm eV}$ and
$9.4\times10^{-15}\,{\rm eV}$.

The stability of this order of magnitude under
changes in the waveform approximant, the prior
measure, and the number of live points supports
the numerical consistency of the inferred bound.

The posterior correlations also provide useful
physical information. In particular, the strong
correlation between the magnetic frequency and
the chirp mass reveals the interplay between the
collective geometric correction and the conventional
orbital dynamics. The different frequency
dependences of their contributions to the inspiral
phase nevertheless allow these effects to be
constrained through a joint Bayesian analysis.

The significance of this result is not that it
establishes a nonzero gravitational energy gap,
but that it places a quantitative observational
constraint on a characteristic energy scale
associated with the collective quantum geometry
of the gravitational field.

The present construction is not intended as an
alternative to general relativity. Rather, it
investigates the consequences of the quantum
organization of the gravitational degrees of
freedom, starting from Einstein dynamics.

In this respect, the situation is analogous to
other quantum systems in which the adiabatic
elimination of fast degrees of freedom induces
geometric structures and modifies the collective
spectrum without changing the underlying
fundamental theory.

An important direction for future investigations
is the determination of the projected gravitational
interaction vertices and the corresponding
renormalization-group trajectory. This would
allow the observational constraint obtained in
the present work to be related more directly to
the asymptotic infrared geometry of the
gravitational field.

More generally, the emergence of magnetic algebras,
dressed states, and collective infrared scales
suggests a common geometric framework for
investigating the infrared structure of quantum
electrodynamics, quantum chromodynamics, and
quantum gravity.

The possibility of constraining these emergent
scales through physical observables opens a
particularly interesting direction for the study
of the infrared dynamics of quantum field theories.

The main conclusion of this work is that the
collective infrared regime of quantum gravity
provides a physically motivated and observationally
accessible setting in which to investigate the
quantum geometry of the gravitational field.
\begin{acknowledgments}
It is a pleasure to thank my colleagues F.~ Mendez,
J. ~C.~ Retamal, and Natalia~ Tapia-Arellano for many
valuable discussions. This work was supported by
DICYT (USACH), Grant No.~042531GR\_REG, and the
Alexander von Humboldt Foundation.
\end{acknowledgments}

\end{document}